\documentclass[fleqn,usenatbib]{mnras}

\usepackage{newtxtext,newtxmath}

\usepackage[T1]{fontenc}

\DeclareRobustCommand{\VAN}[3]{#2}
\let\VANthebibliography\thebibliography
\def\thebibliography{\DeclareRobustCommand{\VAN}[3]{##3}\VANthebibliography}

\usepackage{graphicx}	
\usepackage{amsmath}	
\usepackage{xcolor}
\usepackage{multirow}   
\usepackage{multicol}
\usepackage{booktabs}   
\usepackage{soul}
\usepackage{orcidlink}

\title[MIGHTEE-POL Data Release]
{MIGHTEE polarization Data Release 1: A deep 1-GHz survey of extragalactic and Galactic polarization.}

\author[A. R. Taylor et al.]{
A. R. Taylor$^{1,2,3}$\orcidlink{0000-0001-9885-0676}\thanks{E-mail: russ@idia.ac.za},\
S. Sekhar$^{1,2,3,4}$, 
L. Heino$^{1,2,5}$\orcidlink{0000-0002-1282-4272}, 
J. M. Stil$^{6}$\orcidlink{0000-0003-2623-2064}, 
L. Rudnick$^{7}$\orcidlink{0000-0001-5636-7213}, 
S. Ranchod$^{8,9}$\orcidlink{0000-0002-0235-8300},
\newauthor
M. Jarvis$^8$\orcidlink{0000-0001-7039-9078},
F. Cavallaro$^{10}$\orcidlink{0000-0003-1856-6806},
W. Silima$^{1,2}$\orcidlink{0000-0001-8431-1145}
\\
$^1$Inter-University Institute for Data Intensive Astronomy, Cape Town, 
South Africa\\
$^2$ Department of Astronomy, University of Cape Town, South Africa \\
$^3$ Department of Physics and Astronomy, University of the Western Cape, South Africa\\
$^4$ National Radio Astronomy Observatory, Socorro, New Mexico, USA \\
$^5$ INAF, Osservatorio Astrofisico di Catania, Via Santa Sofia 78, 95123 Catania, Italy \\
$^6$ Department of Physics and Astronomy, University of Calgary, Calgary, Canada \\
$^7$ School of Physics and Astronomy, Minnesota Institute for Astrophysics, University of Minnesota, Minnesota, USA \\
$^8$ Department of Physics, University of Oxford, Keble Road, Oxford, OX1 3RH, UK \\
$^9$ Max-Planck Instit\"{u}t f\"{u}r Radioastronomie, Auf dem H\"{u}gel 69, 53121 Bonn, Germany \\
$^{10}$ INAF–Osservatorio Astrofisico di Catania, Via S. Sofia 78, I-95123 Catania, Italy 
}

\pubyear{2026}

\begin{document}
\label{firstpage}
\pagerange{\pageref{firstpage}--\pageref{lastpage}}
\maketitle

\begin{abstract}
We present the polarization Data Release 1 of the MeerKAT International
GHz Tiered Extragalactic Exploration (MIGHTEE) survey in the XMM-LSS
and COSMOS fields. We performed Rotation Measure synthesis over 886--1510 MHz
for 117\,669 continuum components across 18.77 deg$^2$, reaching a
noise level of approximately 2 $\mu$Jy beam$^{-1}$. Polarized emission
is detected from 1805 components (96 deg$^{-2}$), with a median
Faraday-depth uncertainty of 1.3 rad m$^{-2}$; approximately 27\%
show evidence of Faraday complexity, preferentially at low fractional
polarization. The total-intensity spectra of polarization detections
flatten toward fainter flux densities, whereas non-detections steepen
again below approximately 2 mJy. Positive spectral curvature becomes
more prevalent among polarized sources below this threshold. The
median polarization spectral index increases toward fainter flux
densities, indicating preferential detection of weakly depolarized
sources. Above 10 mJy, the fractional-polarization distribution has
a median of $2.02 \pm 0.12$\%. Modelling the detection fraction and
detected polarization suggests a transition near 2 mJy to a
distribution with a lower median and broader high-polarization tail.
Source Faraday depths correlate strongly with those of diffuse foreground Galactic polarized emission. After foreground subtraction, residual Faraday
depths have an RMS of 13.5 rad m$^{-2}$ and broad non-Gaussian wings.
Their dispersion increases at lower fractional polarization,
consistent with depolarization by an external screen containing
spatially correlated Faraday structure. The Faraday grid also reveals
sub-degree Galactic magnetic-field reversals associated with
interstellar-medium transitions, implying coherent line-of-sight
fields of several $\mu$G.
\end{abstract}




\section{Introduction}

The MeerKAT telescope is the precursor of the Square Kilometre
Array mid-frequency dish array that will begin deployment later
this decade on the Karoo Plateau in South Africa. The MeerKAT
MIGHTEE survey \citep{Jarvis_2016} is undertaking deep radio imaging
of four extragalactic fields: COSMOS, XMM-LSS, CDFS, and ELAIS-S1.
All fields are being observed at L-band from 880--1680 MHz, in
multiple pointings that are mosaicked to a broad-band sensitivity
of approximately $2\,\mu$Jy beam$^{-1}$ and resolution of $\sim$5 arcseconds. The MIGHTEE project is
creating complementary science data products for total-intensity
continuum, H\,{\sc i} spectral-line, and spectro-polarimetric
science. The H\,{\sc i} component is a deep, blind survey of the
neutral-gas content of galaxies, extending to intermediate redshift
\citep{Maddox_2021}. Together these data provide a means of studying
the relationship between atomic gas, star formation, radio activity,
and magnetic-field structure over a significant period of galaxy
evolution.

Radio polarimetry provides information that is not available from
total intensity alone. The fractional polarization, polarization
spectrum, and structure in Faraday depth probe the ordering of
magnetic fields and the thermal plasma within radio sources and
their environments, as well as Faraday foregrounds.
Broad-band spectro-polarimetry can reveal multiple or distributed
Faraday components that remain unresolved in
narrow-band polarization measurements
\citep{OSullivan_2012,Rudnick_2023}. Deep polarization imaging
extends these measurements to flux-density levels where the
radio-source population changes from being dominated by active
galactic nuclei to including an increasing contribution from
star-forming galaxies at intermediate redshifts
\citep{Taylor_2015}. In combination with the extensive
multi-wavelength information available in the MIGHTEE fields, the
data can be used to investigate how magnetic-field structure,
Faraday complexity, and depolarization depend on radio morphology,
spectral properties, host-galaxy type, environment, and redshift. It also provides a unique high-resolution probe of the Faraday rotation through the Milky Way galaxy. The
low surface brightness sensitivity of MeerKAT
also reveals the diffuse polarized emission of the Milky Way itself on sub-arcminute scales.

The simultaneous availability of MIGHTEE H\,{\sc i} data provides
a particularly useful complement to the polarization measurements.
For galaxies detected in both data sets, the polarization and
Faraday properties can be compared with H\,{\sc i} mass,
distribution, and kinematics to investigate whether depolarization
and Faraday complexity depend on the neutral-gas content or
dynamical state of the host galaxy. 

A dense grid of Faraday depths provides a sensitive probe of
magnetized plasma between the radio sources and the observer
\citep{Beck_2004,Heald_2020}. Such grids can be used to
study magnetic fields in intervening galaxies and their haloes
\citep{Bernet_2012}, galaxy groups and clusters, and the
intergalactic medium and magnetic cosmic web
\citep{Vernstrom_2019,Malik_2020}. These applications require an
accurate separation of the source-local, intervening, and Galactic
contributions to the observed Faraday depth. Reconstructions of
the Galactic Faraday sky show coherent foreground structure over
a wide range of angular scales
\citep{Oppermann_2015,Hutschenreuter_2022}. As the density and
precision of Faraday-depth grids increase, Galactic structure on
sub-degree scales becomes increasingly important. Deep
polarization surveys therefore provide both a probe of
extragalactic magnetism and a detailed view of the magnetized
Galactic interstellar medium.

Recent deep polarization surveys have extended studies of the polarized radio-source population to increasingly faint flux densities, while demonstrating the importance of survey area, observing frequency, and angular resolution. At 1.4 GHz, \cite{Berger_2021} detected 150 polarized sources over 6.5 deg$^2$ in the Lockman Hole, reaching a polarized-intensity noise of approximately $7\,\mu$Jy beam$^{-1}$. Their subsequent Apertif survey around GOODS-N yielded 1182 polarized sources over 47.4 deg$^2$, finding no strong dependence of fractional polarization on total-intensity flux density and highlighting sample variance as a possible contributor to differences between surveys \citep{Berger_2025}. MeerKAT observations of the Fornax cluster have since produced a substantially denser RM grid, with 508 polarized sources over 6.35 deg$^2$, or approximately 80 deg$^{-2}$, enabling detailed investigation of the magnetised intracluster medium \citep{Loi_2025}. At higher frequency and finer angular resolution, \cite{Ranchod_26} detected 65 polarized sources in the VLA-COSMOS 3-GHz survey at $1.5''$ resolution and a Faraday-spectrum sensitivity of $2.6\,\mu$Jy beam$^{-1}$, but found no polarized star-forming galaxies. These studies leave open the behaviour of the underlying fractional-polarization distribution at faint flux densities and the contribution of star-forming galaxies to the polarized population. Addressing these questions requires deep observations over substantial sky areas, together with broad-band spectral information to characterise depolarization and Faraday complexity. MIGHTEE combines these capabilities in extragalactic fields with extensive multi-wavelength coverage, providing a larger sample for investigating faint-source polarization and a dense grid for separating source-associated Faraday rotation from Galactic foreground structure.

An initial early-science data release comprising one pointing in
COSMOS and three pointings in XMM-LSS was presented by
\citet{Taylor_2024}. In this paper we describe the first MIGHTEE
polarization data release from all  observations
of COSMOS and XMM-LSS. 
We present the images and catalogues, characterise the instrumental polarization, examine the spectro-polarimetric properties of the polarized source population, and use the resulting dense
Faraday-depth grid to investigate both source-associated Faraday
rotation and structure in the Galactic foreground.

In addition to the polarized source catalogues, the data release includes
broad-band full-Stokes images, frequency-resolved $I$, $Q$, $U$,
and $V$ image cubes, and on-source and local-background spectra
for the MIGHTEE continuum sources. These products enable
alternative Faraday-synthesis and $QU$-fitting analyses, searches for weak or Faraday-complex emission, statistical measurements through stacking, and studies of diffuse Galactic polarization. They also provide a test bed for the calibration, source detection,
foreground modelling, and statistical methods that will be
required for the much larger polarization surveys planned with
the SKA and its precursors \citep{Heald_2020}.

\section{Observations}
MeerKAT is an array of 64, 13.5-meter diameter radio antennas located in the Karoo Plateau in South Africa \citep{Jonas_2016}.  The MIGHTEE 
observations of XMM-LSS and COSMOS comprise 44 overlapping pointings for XMM-LSS and 15 pointings for COSMOS. 
Typically, each pointing was observed for about 8 hours, and the number of antennas participating in an observation ranged from 
a minimum of 59 to a maximum of the full array of 64.

For the XMM-LSS pointings J1939-6342 was used as the primary calibrator for calibration
of the flux density scale and complex bandpass. Time-dependent gain was tracked
by observation of the secondary calibrator J0201-1132 every 20 to 30 minutes during the 8 hour track. The polarized source J0521+1638 (3C138) was used for absolute polarization angle and observed once or twice during a track.
For COSMOS the primary calibrator was J0408-6565, the secondary was J1008+0740, and J1331+3030 (3C286)
was used for polarization angle calibration.  Observations taken in 2018 used the 4096 channel correlator mode.  Observations after 2020 were taken with 32768 channels. In that case the visibility data were averaged to 4096 channels before processing.

\section{Data Processing}
\subsection{Processing of individual pointings}
The visibility data were calibrated and imaged in full polarization mode on the ilifu cloud facility using the \textsc{CASA}-based IDIA pipeline\footnote{\url{https://idia-pipelines.github.io/docs/processMeerKAT}}.
The processing steps for the individual pointings are the same as reported by 
\cite{Taylor_2024}. 
Data in frequency ranges with strong persistent RFI (933--960\,MHz, 1163--1299\,MHz, and 1525--1630\,MHz) are not included.

No correction for ionospheric Faraday rotation was applied. Approximately 59\% of the XMM-LSS and 68\% of the COSMOS observing time occurred at night. To quantify the expected ionospheric contribution, we calculated the RM over the target observing intervals using UPC UQRG total-electron-content maps and the IGRF geomagnetic-field model through Spinifex v2.0 \citep{Mevius_2025}. The observation-averaged contributions have medians of -0.44 and -0.57 rad~m$^{-2}$ for XMM-LSS and COSMOS, respectively, with observation-to-observation standard deviations of 0.37 and 0.10 rad~m$^{-2}$. These estimates are consistent with the typical nighttime ionospheric RM contribution of approximately -0.5 rad~m$^{-2}$ at MeerKAT discussed by \cite{Perley_2026}.

Spectro-polarimetric $(I,Q,U,V)$ hypercubes are created for each pointing from the calibrated visibilities for the calibrators and the self-calibrated visibilities of the target fields using the IDIA cube generation 
pipeline\footnote{\url{https://github.com/idia-astro/frocc}}. 
Full-band cubes were created a common beam over frequency.  
Imaging the entire band optimizes for precise RM synthesis, and the common 
beam determined by the lowest frequency, providing a uniform intensity scale over the band.
In addition multi-term multi-frequency synthesis (MT-MFS, \citealt{rau2011multi}) broadband images are created in full Stokes. For the MT-MFS images, only visibilities at frequencies below 1380\,MHz are used to avoid the strong beam squint and associated polarization leakage at the high end of the band \citep{asad_2021,Sekhar_2022}.
All images were constructed for each field using \textsc{casa} \texttt{tclean}. 

Image products created for each field include:
\begin{itemize}
    \item Two sets of MT-MFS broadband $I,Q,U,V$ as well as polarized intensity and polarization angle images with Briggs' robust weighting \citep{briggs_95} of -0.5 and +0.4. 
    \item Two, spectro-polarimetric $I,Q,U,V$ hypercubes with a Briggs' robust weighting of +0.0 and -0.4. 
\end{itemize} 
For the broad-band images the clean deconvolution is carried out over the entire primary beam in MT-MFS mode with \texttt{nterms=2} and \texttt{gridder = wproject} with 768 $w$ planes.

The hypercubes span a frequency range of 794 MHz (886--1680 MHz) with 
channel width of 2.51 MHz. 
Channel images are constructed using all visibility frequency channels within 
each 2.51 MHz band with \textsc{CASA} \texttt{tclean} in multi-frequency synthesis mode 
(\texttt{specmode = 'mfs'}) and the w-projection gridder with 512 $w$ planes.
Channel image frames within the three frequency ranges removed due to the presence of strong, persistent interference are replaced with NaNs. 
The hypercube images are smoothed in the image plane to a common resolution per channel of $18''$ and $15''$ for Briggs robust 0.0 and -0.4 respectively.

\subsection{Mosaicking}
\label{sec:images}
The MT-MFS images and hypercubes from each pointing were mosaicked together using the \textsc{CASA} 
\texttt{linearmosaic} tool to create the primary beam weighted mosaic. For the broad-band MT-MFS image mosaics, wide-band primary beam responses were constructed using the prescription for the frequency dependence of the MeerKAT primary beam  from the \texttt{katbeam}\footnote{\url{https://github.com/i4Ds/katbeam} } modelling software. 
Due to variations in $(u,v)$ coverage between pointings, the synthesized beam dimensions vary between observations. Consequently, a raw mosaic of individual images would result in synthesized beam that varies across the mosaic. To construct a mosaic with a uniform angular resolution, before 
running \texttt{linearmosaic} the individual pointings are smoothed to the minimum beam dimension that encompasses all the beams of the individual pointings.

Because of the change in the primary beam with frequency, the effective frequency of radio emission changes with offset from the pointing direction in wide-band images.
Consequently the effective frequency of the radio emission in the MT-MFS mosaic images changes with position. 
An effective frequency mosaic is generated for each mosaic by mosaicking effective frequency images for each pointing with the same mosaic weights as the target fields. The effective frequency mosaic image gives the effective frequency of the flux density at each pixel for a source with a flat spectrum ($\alpha = 0$).

\begin{figure}
    \centering
    \includegraphics[width=\columnwidth]{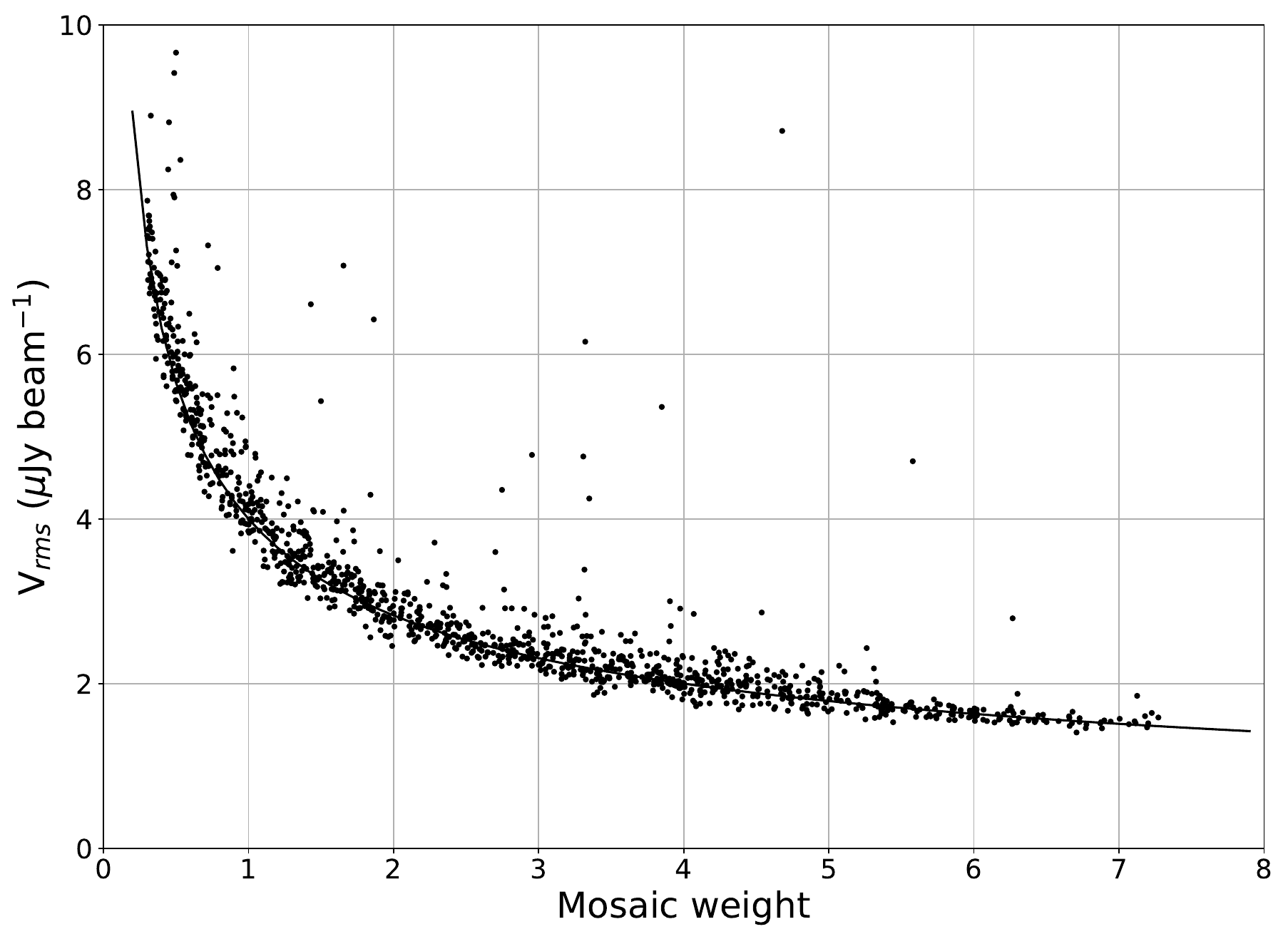}
    \caption{RMS of the Stokes $V$ XMM-LSS robust = -0.5 MT-MFS image in the annulus around radio sources 
    as a function of the mosaic weight at the radio source positions.  The solid black line is a fit described in the text.}
    \label{fig:noise_vs_w}
\end{figure}

Additionally, images of the mosaic weights, $w$, are included for
each MT-MFS mosaic.  The RMS noise in the Stokes $V$ MT-MFS image 
with robust -0.5 as a function of mosaic weight is shown in Figure~\ref{fig:noise_vs_w}.  The noise is well represented by the function
$$
V_{\rm RMS} = \frac{4.0}{\sqrt{w}}\quad \mu{\rm Jy\,beam^{-1}}.
$$
The median mosaic weight at robust = -0.5 is 2.52 for XMM-LSS and 2.12 for COSMOS. 

The spectro-polarimetric cubes are comprised of 317 equally spaced channels. Each
channel is a mosaic of the individual pointings. Because of visibility data flagging
some channels, particularly near the edge of the bands with persistent RFI have slightly
fewer pointings.  
Each 2.51\,MHz wide channel has image of Stokes $I$, $Q$, $U$ and $V$.
The data are presented as 4D hypercubes of (RA, DEC, Frequency, Stokes).  

\begin{figure*}
    \centering
    \includegraphics[width=0.96\textwidth]{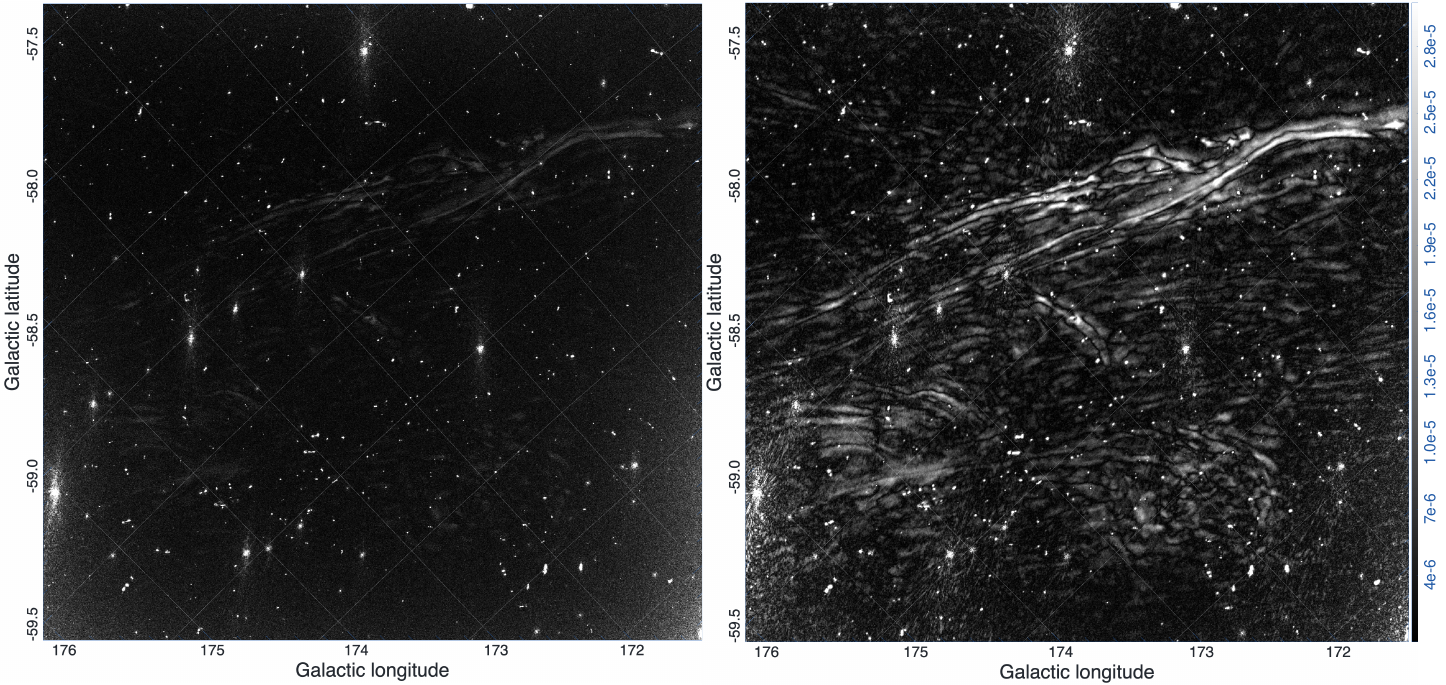}
    \caption{Broad-band MT-MFS linear polarized intensity images of XMM-LSS with Briggs
    robust = -0.5 (left) and +0.4 right.  Low-brightness, filamentary diffuse polarized emission from the Galactic Faraday screen becomes visible at higher robust.  The coordinate grid is
    Galactic coordinates.}
    \label{fig:xmmlss_pi}
\end{figure*}

\begin{figure}
    \centering
    \includegraphics[width=0.96\columnwidth]{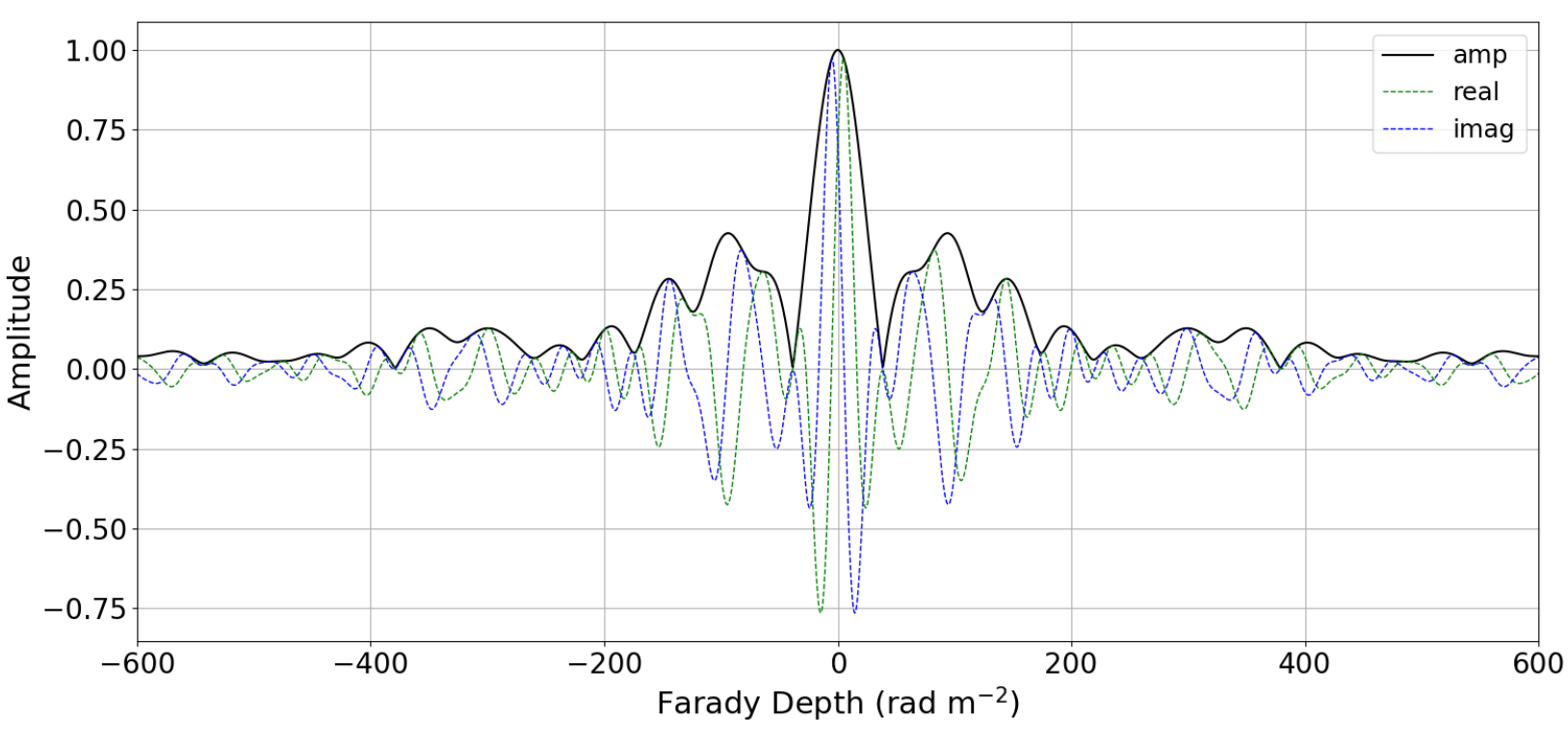}
    \caption{Typical RM transfer function for frequencies from 887-1510\,MHz.
    The transfer function is shown for $\phi \pm 600$\,rad\,m$^{-2}$ to better display
    the central structure. 
    The solid black line is the amplitude. The main lobe of the transfer
    function has a full-width of 47 rad~m$^{-2}$.  The missing sections of the band result in sidelobes of about 40\%. 
    }
    \label{fig:rmtransfer}
\end{figure}

The properties of the MT-MFS and hypercube mosaics are listed in Table~\ref{tab:images}. 
The median Stokes $V$ noise per channel in the last column is the standard deviation of the
data in the inner 50\% of the Stokes $V$ image mosaics.
The MT-MFS broadband robust = -0.5, $Q$, $U$ mosaic images provide a higher
resolution polarization image compared to the hypercubes.  
The MT-MFS images with robust = +0.4, gives high weight to the short baselines, and are included to optimise for sensitivity to low surface brightness polarized emission.   
Both XMM-LSS and COSMOS show low-brightness diffuse polarized emission attributable to Faraday rotation of the Galactic synchrotron emission by a foreground Galactic interstellar medium. This effect is shown in Figure~\ref{fig:xmmlss_pi} that compares images of XMM-LSS with 
Briggs robust = -0.5 and +0.4.  Extensive filamentary diffuse emission is visible in the
robust = +0.4 image.  This phenomenon is discussed in more detail in section \ref{sec:ISM}.

The full-width of the RM transfer function (FWRMTF) over the sampled frequency band is about 47\,rad\,m$^{-2}$, see Fig.~\ref{fig:rmtransfer}.
A significant Faraday depth will depolarize in the broadband images.  
However, the typical Faraday depth of the polarized sources (Fig.~\ref{fig:fd_distributions}) is much less than the FWRMTF, so most sources are also detected in the MT-MFS images, if somewhat attenuated.  Reference should be made to the observed Faraday depth of a source when interpreting the MT-MFS $Q,U$ values.

\begin{table*}
    \centering
    \begin{tabular}{|c|ccccc|rc|ccc}
    \hline
          Field & \multicolumn{4}{c}{Coordinates} &  robust & \multicolumn{2}{c}{Resolution} &  Number of &  Number of & median Stokes V  \\
          & \multicolumn{2}{c}{Equatorial} & \multicolumn{2}{c}{Galactic} && major $\times$ minor & pa  & pointings & channels & noise per channel  \\
          &RA&DEC&latitude&longitude&&&&&& ($\mu$Jy\,beam$^{-1}$)  \\

    \hline
          XMM-LSS &  02 21 40 & -05 15 00 & 171.43$^{\circ}$ & -59.33$^{\circ}$ & -0.5 & $10.7'' \times 10.5''$ & $-33^{\circ}$ & 44 & 1 & ~~2.1 \\
          XMM-LSS & &&& & +0.4 & $15.1'' \times 12.2''$ & $-10^{\circ}$& 44 &  1 &  ~~1.7 \\
          XMM-LSS & &&& & -0.4 & $15.0'' \times 15.0''$ & & 44 & 317 & 17.3  \\
          XMM-LSS & &&& &~0.0& $18.0'' \times 18.0''$ &  & 44 & 317 & 14.7  \\
          COSMOS & 10 00 29&  +02 12 00 & 236.83$^{\circ}$ & 42.12$^{\circ}$ & -0.5 & $9.3'' \times 8.3''~~$ & $-20^{\circ}$ & 15 & 1 &~~2.3 \\
          COSMOS & & && & +0.4 & $14.1'' \times 11.0''$ & $-13^{\circ}$ & 15 & 1 & ~~1.7 \\
          COSMOS & & &&  & -0.4 & $15.0'' \times 15.0''$ & & 15 & 317 & 13.0  \\
          COSMOS & & && & ~0.0 & $18.0'' \times 18.0''$ &  & 15 & 312 & 12.8    \\
    \hline
    \end{tabular}
    \caption{Image and Cube Properties.}
    \label{tab:images}
\end{table*}

\section{Source polarization}
\subsection{Spectro-polarimetry}

The total intensity continuum images and catalogues for the
MIGHTEE fields are created by the MIGHTEE continuum working group.
These results, including total intensity radio source catalogues, have recently been 
published by \cite{Hale_2025}.
The positions of radio components in the 8.9\,arcsec resolution source catalogues for 
XMM-LSS and COSMOS were used to search for associated polarized emission.

Spectro-polarimetric data is derived for all sources with a mosaic weight
in the MT-MFS polarization images greater than 0.3.
The sky solid angles covered are 4.84 deg$^2$ and 13.93 deg$^2$ for COSMOS and XMM-LSS respectively.
For each radio source position we extracted the $I,Q,U,V$ spectral profiles at the nearest pixel to the source position in the smoothed cube.  
The 15$''$ synthesized beam in the cube is heavily over-sampled (10 pixels per FWHM), so the amplitude of the nearest pixel to the source position accurately represents the peak intensities.

As part of the data extraction the observed Stokes $I$ spectrum of peak fluxes for each source over the full 880 to 1680 MHz band was fit by a power law function of the form
\begin{equation}
    I(\nu) = I_o \biggl(\frac{\nu}{\nu_o}\biggr )^{\alpha + \kappa \ln{(\nu/\nu_o)}},
    \label{eqn:specfit}
\end{equation}
where $\nu_o$ is the mean frequency, typically 1.115\,GHz. 
The fitted value $I_o$ is therefore the peak intensity at $\nu_o$. 
In cases where the fitted value of $\kappa$ is less than three times the error, we  have set $\kappa$ = 0 and fit to a pure power law, $\alpha$. 
A small fraction of the fainter continuum sources do not produce reliable Stokes $I$ models. 
The number of sources with successfully extracted spectra is 
 90,675 for XMM-LSS and 26,994 for COSMOS.

As seen in Figure~\ref{fig:xmmlss_pi}, the image cubes contain low-level, diffuse polarized signals arising from small-scale variations (i.e., $\lesssim$ arcminutes) in the polarized Galactic synchrotron emission, arising either from differential Faraday rotation or variations in the magnetic field direction.
  
To measure and remove this emission from the compact source spectra,  ``background'' spectra ($Q_{\rm bkgd}$, $U_{\rm bkgd}$) were derived for each source from the average $U$ and $Q$ signal in an annular box around the source in each frequency channel. The width of the annulus is 26 pixels (39$''$).   
The half-width of the central hole is $\Delta = 4\,\theta_s$,
where $\theta_s$ is the semi-major axis of the source from the pyBDSF fit.
The area of the annular box is $\sim$39 beam solid angles.  The standard deviation of
the values in the background box in each channel was used as an estimate of the local $Q,U,V$ RMS per channel in the vicinity of the source.  
(see Table~\ref{tab:images}).

\subsection{Polarization Leakage}
\label{sec:leakage}

On-axis leakage residuals after calibration are measured to be about 0.1\%.  However, the leakage residuals over the wide-field mosaic are determined by the time-averaged, mosaic weighted primary beam leakage pattern. Across MeerKAT L-Band, the peak off-axis leakage value is typically 1-2\% \citep{Sekhar_2022, devilliers_2022meerkat} for a snapshot observation. However the peak leakage is attenuated by two effects : (a) time averaging across an entire track and (b) mosaic weighting, which preferentially down-weights the higher leakage regions of the beam, which are typically further away from the beam centre.

We produce frequency-dependent, leakage mosaic images using the software package \texttt{plumber} \citep{sekhar_2021_plumber}\footnote{\url{https://github.com/ARDG-NRAO/plumber}}. A full-Stokes primary beam (PB) was generated for every pointing in the mosaic at 15 equally-spaced frequencies across the imaging band. Each PB is a parallactic angle (PA) weighted average. Weighting by PA rather than time is necessary since PA varies non-linearly with elevation.

\begin{figure}
    \centering
    \includegraphics[width=0.96\columnwidth]{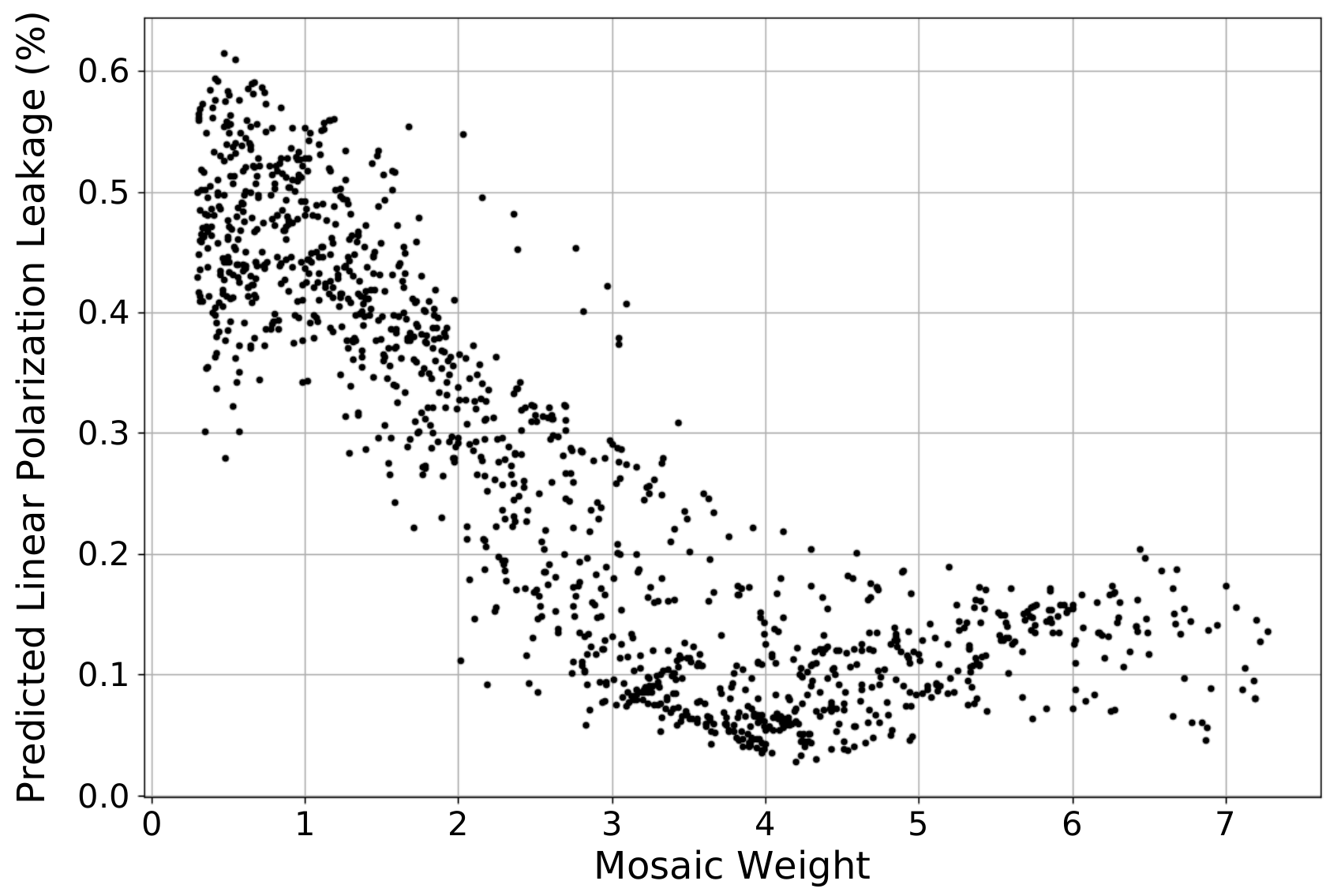}
    \caption{The leakage amplitude versus mosaic weight for polarized sources in XMM-LSS. The leakage amplitude is derived from Rotation Measure synthesis on the leakage cube at the locations of the polarized sources.}
    \label{fig:P_leakage}
\end{figure}

The averaged PBs are then mosaicked together using the same procedure that is used for the science images to generate the leakage mosaic cubes in Stokes-$Q$, -$U$, and -$V$. We find that the leakage in the map is strongly dependent on mosaic weight, as expected. To estimate
the magnitude of the leakage we performed RM synthesis on the
leakage cube at the locations of the polarized sources. 
Figure~\ref{fig:P_leakage} shows the amplitude of the peak of the
Faraday depth spectrum of the leakage cube at the locations of
the polarized sources in XMM-LSS. At the highest mosaic weights, the predicted leakage is typically $0.1 - 0.2$\%.  
The leakage rises to $\sim1$\% at the edges of the mosaic.

\begin{figure}
    \centering
    \includegraphics[width=0.96\columnwidth]{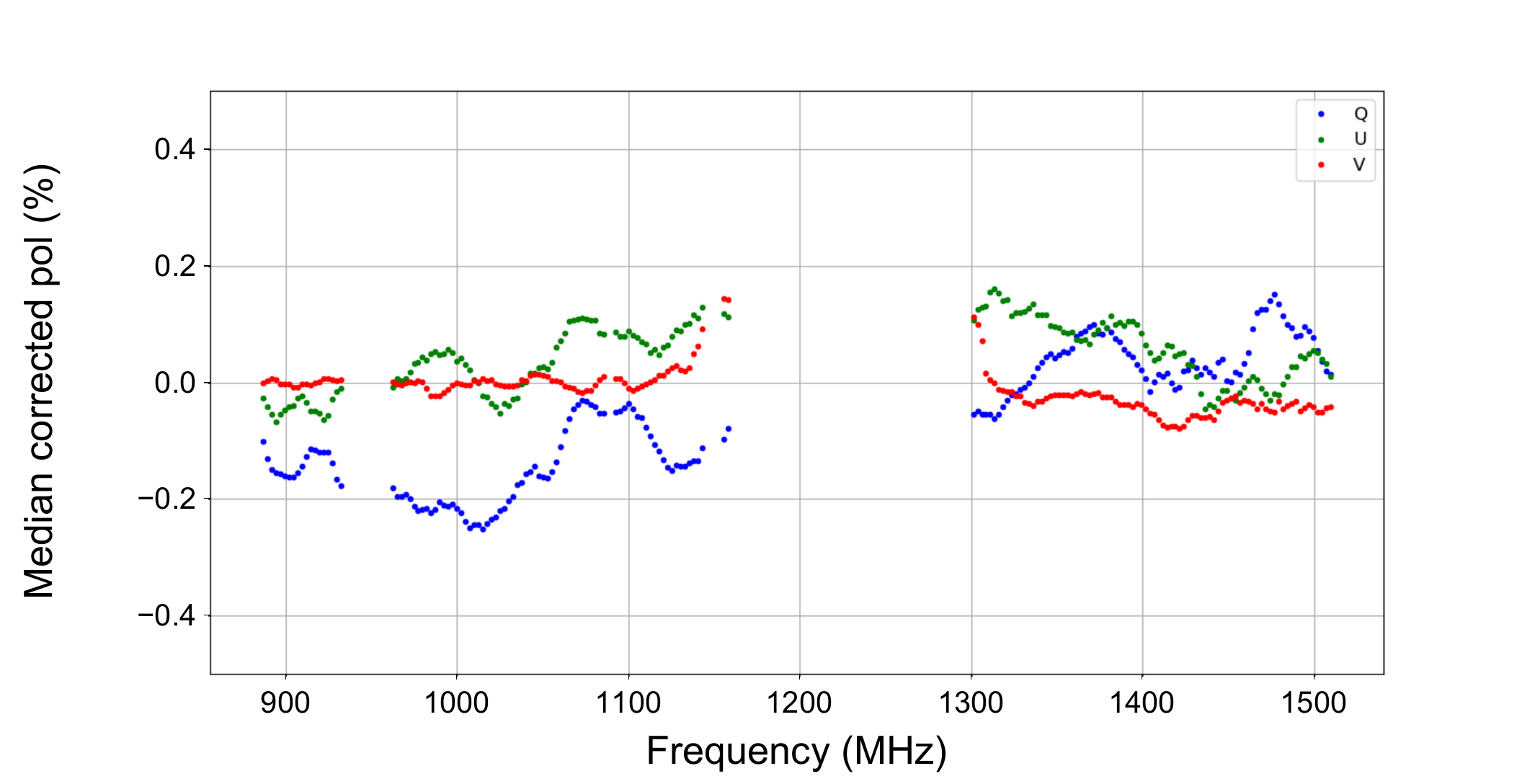}
    \caption{Median corrected fractional polarization spectra for 362 sources with peak total intensity above 5\,mJy in XMM-LSS, Stokes $Q$ (blue), and Stokes $U$ (green), Stokes $V$ (red).}
    \label{fig:residual_leakage}
\end{figure}

We corrected for the leakage by removing a spline-interpolation of 
frequency dependence of the leakage in $Q$ and $U$ from the observed fractional polarization spectra for each polarized source.  To assess the 
efficacy of the correction we applied the correction to 362 sources
in XMM-LSS with peak total intensity greater than 5\,mJy\,beam$^{-1}$. 
These sources are arranged randomly over the mosaic. 
For a typical per channel noise of 17\,$\mu$Jy\,beam 
(see Table~\ref{tab:images}), 0.1\% polarization will
have a signal-to-noise on the median over 362 sources of $\sim$1 per channel.  
For Stokes $V$, where source polarization is rare and typically small, this provides a direct measure of the residual leakage.   In Stokes $Q$ and $U$,
the source polarization should stochastically approach a mean of zero.  The $Q$ and $U$ spectra are thus upper limits to the residual median polarization leakage.   The median residual spectra
for the 362 sources is shown in Figure~\ref{fig:residual_leakage}. 
To increase signal-to-noise, these spectra have been boxcar smoothed over 5 frequency channels. In the lower half of the band, there may be a residual bias of $\sim 0.1\%$ in $Q$, while for the upper half, and for all of $U$, the residual leakage is consistent with zero.  The scatter as a function of frequency is $< 0.1\%$; this is consistent with the expected scatter of $\frac{2\%}{\sqrt{362}}\approx 0.1\%$ from averaging over 362 sources. 

The Stokes $V$ spectrum has very low amplitude at the low-frequency end of the spectrum, and remains below 0.1\% everywhere, 
except for a small number of channels near the central gap
where the effects of low-level RFI are seen.  The RMS scatter
of $V$ over the spectrum is 0.041\%.  
The Stokes $U$ median residual remains below 0.2\% over the full 
band. Stokes $Q$ is slightly above 0.2\% around 1000 MHz, but is otherwise lower.  The RMS scatter in $Q$ and $U$ over the band 
is 0.11\% and 0.065\% respectively.  Since these spectra are upper limits on median residual leakage, we conservatively estimate that the residual leakage in linear polarization is less than 
$0.1-0.2$\% over the entire band.
Rotation Measure synthesis of a typical leakage signal shows
a complex structured spectrum centred near zero Faraday depth but extending over $\pm 200$\,rad\,m$^{-2}$.

\subsection{Detection of polarized Emission}
\label{sec:pol_detections}
To search for significant polarized emission from the radio sources, Faraday depth spectra were constructed from the background-corrected Stokes spectra of each total intensity component,  
as well as for a nearby off-component position that is offset  from the component by $\Delta$.
The component density in the total intensity image is quite high.  
Care was taken to ensure that the off-component position did not 
coincide with a component that has peak intensity greater than 100$\mu$Jy\,beam$^{-1}$.
The complex Faraday depth spectrum is calculated as
\begin{equation}
    F(\phi) = \biggl(\frac{1}{\sum_{j=1}^N w_j}\biggr ) \sum_{j=1}^N P_j e^{-2 i \phi  (\lambda_j^2-\lambda_o^2)} \cdot w_j.
    \label{eqn:faraday}
\end{equation}
Here the sum is over all channels, $j$, $\lambda_o$ is set to 0.214\,m, corresponding to a frequency of 1400\,MHz,and
\begin{equation}
    P_j = (Q-Q_{\rm bkgd})_j + i (U-U_{\rm bkgd})_j.
    \label{eqn:background}
\end{equation}
The RM synthesis weights are 
\begin{equation} \label{eqn:weights}
    w_j = \biggl (\frac{1}{\sigma_{QU_j}} \biggr )^2,
\end{equation}
where $\sigma_{QU_j}$ is the average of the $Q$ and $U$ local background RMS in channel $j$.

Faraday depth spectra were constructed, using data at frequencies less than 1510\,MHz, over a Faraday depth range of $\pm$1000\,rad\,m$^{-2}$. 
With the missing frequency range between 1163-1299\,MHz there are typically 172 channels below 1510\,MHz in COSMOS and 176 channels in XMM-LSS.
Figure~\ref{fig:rmtransfer} shows a characteristic RM transfer function.
The missing frequency range creates 
strong sidelobes of about 40\% at an offset of about  $\pm$95\,rad\,m$^{-2}$ from the main lobe.  
The main lobe of the amplitude of the transfer function has a typical width of 47\,rad\,m$^{-2}$.  
For a maximum observing frequency of 1510 MHz, the conventional maximum Faraday-depth scale is $\simeq$80\,rad\,m$^{-2}$. For a uniform slab Faraday component, the polarization amplitude at this frequency falls to half its zero-wavelength value at a Faraday-depth width of 48.1\,rad\,m$^{-2}$. 
The noise in the RM synthesis spectrum is estimated from the
standard deviation of the real part of the off-component Faraday depth spectrum after background removal.   
The median value is $\sim$2\,$\mu$Jy\,beam$^{-1}$.

The signal-to-noise ratio of the peak of the Faraday depth spectrum was
calculated for both the on-source and off-source positions.
The distribution of the signal-to-noise of the off-source spectra provides a statistical measure of the probability of detecting an RM synthesis peak of a given amplitude without
source signal.  A total intensity dependent detection threshold was derived by fitting the
99.7 percentile of the distribution of off-source signal-to-noise values, equivalent probability 
to the $3\sigma$ threshold for a normal distribution.
The resulting signal-to-noise detection threshold is typically around seven.
At this percentile level, given the large number of components searched, there will be a significant number of spurious
detections. Spurious components above the threshold are dominated by non-Gaussian effects such as  side-lobes of strong components, contamination from the polarization of a nearby source given the lower resolution
of the polarization cube compared to the continuum source catalogue, or signals from  the structure of the foreground Faraday screen (Figure~\ref{fig:xmmlss_pi}).
Every candidate polarized component with signal-to-noise above the threshold was
inspected visually in both the RM synthesis cubes and the MT-MFS images to confirm a valid detection.
Approximately 800 components
were rejected, primarily due false detections from the filamentary emission in XMM-LSS field. 
The visual inspection
criteria that is in addition to the noise threshold may  complicate
future studies of polarized component counts. 
However, this effect is limited to the faintest population. The median flux density of the rejected components was  49\,$\mu$Jy.
Following visual inspection, 
we detect 1273 polarized components in XMM-LSS and 532 polarized components in COSMOS, corresponding to 92 and 110 sources per square degree.
To avoid confusion with Faraday depth components, for the remainder of this paper we will refer to the detected polarized
components as "sources", except where we explicitly reference component of a multi-component radio source.

\subsection{Polarization and Faraday depth measurement}
\label{sec:polarization}
For the detected polarized radio sources a 
second  Rotation Measure synthesis was redone in fractional 
polarization.
The quantity $P_j$ in equation~\ref{eqn:faraday} is replaced by
\begin{equation}
    p_j = \frac{(Q-Q_{\rm bkgd})_j + i (U-U_{\rm bkgd})_j}{I(\nu_j)}
    \quad = q_j +i u_j
    \label{eqn:pol}
\end{equation}
Here $I(\nu_j)$ is the model of the peak
Stokes I intensity from Equation~\ref{eqn:specfit}.
The weights become
\begin{equation} \label{eqn:QU_weights}
    w_j = \biggl (\frac{I(\nu_j)}{\sigma_{QU_j}} \biggr )^2.
\end{equation}

For each source the amplitude,
position angle and Faraday depth of the
dominant component was derived by a least-squares weighted complex
fit of a single Faraday-thin model to the resulting fractional polarization Faraday depth
spectrum.
The effective frequency of the measurements is the weighted mean frequency of the channels used.
The median effective frequency for the 1805 sources detected
is 1115\,MHz, with standard deviation of 36\,MHz.

\begin{figure}
    \centering
    \includegraphics[width=0.98\columnwidth]{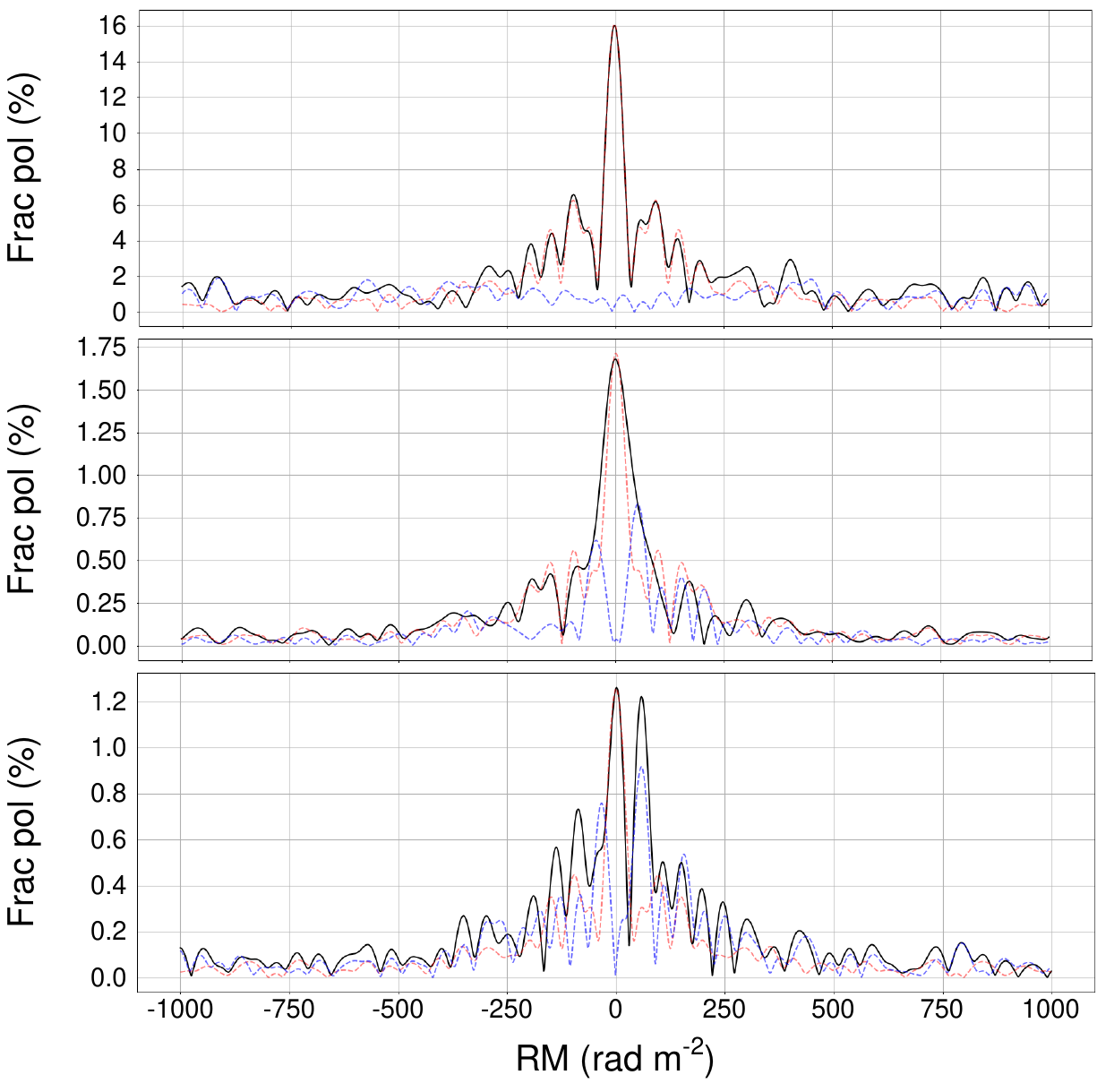}
    \caption{Sample Faraday depth spectra.  In each plot the black curve is the
    raw Faraday depth spectrum.  The red dashed curve is the RM transfer function with the position and amplitude of the strongest Faraday component.  The blue dashed curve is the residual after removing the complex spectrum of
    the Faraday-thin model of the main component. The top plot shows an example
    of a class ``S'' Faraday spectrum, which is well represented by a single unresolved
    Faraday component.  The middle and bottom panels are class ``C'' spectra.  
    The middle panel exhibits a resolved main component. The bottom
    panel shows two separated unresolved components.}
    \label{fig:fd_spectra}
\end{figure}

The Faraday depth spectra of the majority of sources are well represented by a
single Faraday component. 
However, some sources show evidence of a more complex spectrum, showing either additional Faraday components or a broadened response compared to the RMTF.  

In order to search for Faraday complexity, we subtract the primary component model from the complex fractional polarization spectrum of each source.    Note, this differs from the simpler procedure of doing the subtraction in amplitude only. In the amplitude case, the main peak in the Faraday spectrum has a width given by 
\begin{equation}
\Phi_{\rm amp} = \frac{3.8}{\lambda^2_{\rm max}-\lambda^2_{\rm min}},
\end{equation}
whereas the complex spectrum has information on  scales of 
\begin{equation}
\Phi_{\rm complex} \approx \frac{2}{\lambda^2_{\rm max}+\lambda^2_{\rm min}} ,
\end{equation} \citep{Rudnick_2023}, which is 3.9 times smaller in the current case.  As shown in their Figure 9, the residuals after subtraction of a single component using these finer scales  are approximately two times larger, allowing a more sensitive probe for Faraday complexity.  

If the peak amplitude of the residual spectrum is greater than eight times the rms noise of the residual FD spectrum and
greater than the leakage limit of 0.2\%, we classify the spectrum as C.  Otherwise the spectrum is classified as S.  
Figure~\ref{fig:fd_spectra} shows examples of S and C type Faraday depth spectra.
For the large majority class of C spectra (90\%), the secondary
component lies within one RMTF full-width of the primary, as 
depicted in the central panel of Figure~\ref{fig:fd_spectra},
indicating a resolved main component. 

\begin{figure}
    \centering
    \includegraphics[width=0.96\columnwidth]{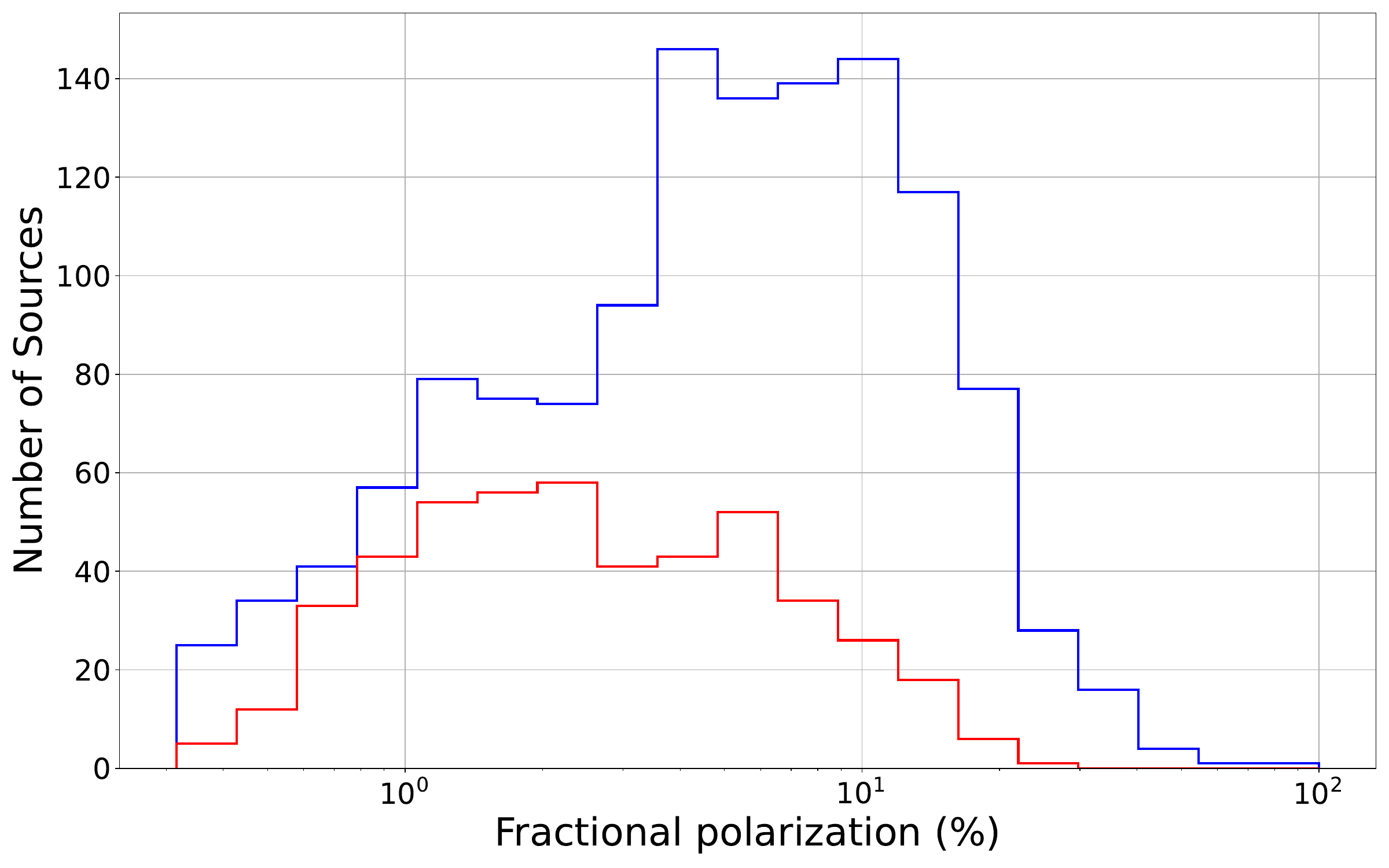}
    \caption{The distribution of fractional polarization for Faraday spectral classes 'S' (blue) and 'C' (red). Complex Faraday spectra are seen predominantly at low fractional polarization.}
    \label{fig:fd_class}
\end{figure}

In the XMM-LSS and COSMOS fields respectively 26\% and 28\% of the polarized sources are class C.
Metrics for measuring complexity vary in the literature.  
Our value of $\sim$27\%, is similar, if somewhat higher, than the 19-22\%  reported in previous studies \citep[see][]{Ranchod_26}.
As shown in Figure~\ref{fig:fd_class}, the fraction of class C sources
is strongly dependent on the fractional polarization of the source. 
At 1\% polarization the fraction of class C sources is $\sim$45\%, and it 
drops to $\sim$15\% at 10\% polarization.

\subsection{Comparison to the NRAO VLA Sky Survey (NVSS)}
To verify the MIGHTEE polarization scale and position
angles, we compared our results to the polarization
reported in the NVSS \citep{Condon_1998}.  The NVSS catalogued linear polarization at
1400\,MHz for sources at Declination greater than -40$^{\circ}$ at 45'' angular resolution and 1$\sigma$ noise of 0.29 mJy.   The level of instrumental 
polarization for the NVSS is $\sim0.3$\%. 

\begin{figure}
    \centering
    \includegraphics[width=\columnwidth]{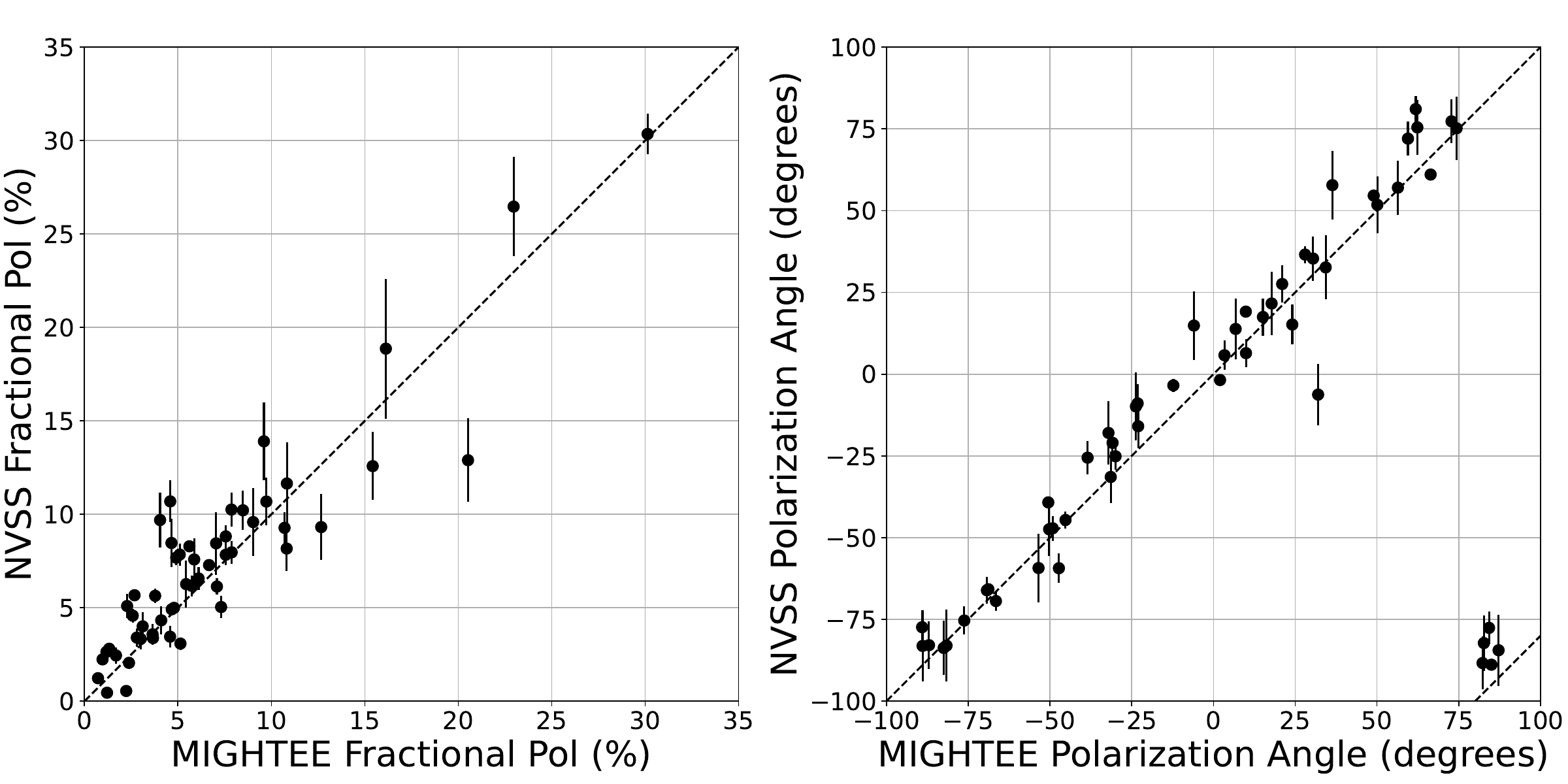}
    \caption{Comparison of NVSS and MIGHTEE fractional polarization (left) and polarization position angle (right). 
    The dashed line in both plots is 1:1}
    \label{fig:nvss_mightee}
\end{figure}

There are 53 MIGHTEE 
polarized sources that are also detected in the NVSS at a signal-to-noise
greater than 5 and with polarization greater than 0.3\%. 
The MIGHTEE and NVSS fractional polarization and polarization position angles 
for these sources are plotted in Figure~\ref{fig:nvss_mightee}.
Given that NVSS and MIGHTEE surveys are over twenty years apart and
at different angular resolution, which would combine closely spaced sources in MIGHTEE, some differences are expected.  However, as seen in the Figure, on average both the
fractional polarization and the polarization position angles of the
NVSS and MIGHTEE polarization agree well to within the errors. 
The cluster of data points at lower right in the polarization position angle
plot, can be attributed to the noise in $U$.  When the position angle is close
to $\pm90^{\circ}$, $U$ is close to zero, and noise can change the sign of $U$ and flip the angle by $\pm180^{\circ}$.

\section{Analysis and Discussion}

A multi-wavelength study into the nature of the polarized radio sources is the subject of a companion paper (Heino et al.\ 2026, in prep.).  In this section we present an 
overview of the radio properties of the polarized emission.

\subsection{Distribution of fractional polarization with flux density}

Several 1.4-GHz studies have reported that the fractional polarization of
radio sources increases toward lower total-intensity flux density
\citep{Mesa_2002,Tucci_2004,Taylor_2007,Grant_2010}. Such a trend could
indicate changes in the radio-source population, magnetic-field structure, or
Faraday depolarization. However, polarization selection can produce a similar
apparent trend because progressively larger fractional polarizations are
required for detection as the total-intensity flux density decreases. Studies
that explicitly considered nondetections have reached different conclusions.
\citet{Hales_2014} found the ATLAS data to be consistent with a
flux-independent fractional-polarization distribution down to 10\,mJy,
whereas the stacking analysis of \citet{Stil_2014} found a gradual increase in
median fractional polarization toward lower flux density.
\citet{Rudnick_2014} found that this increase did not continue into the
faintest GOODS-N population and suggested that changes in polarization
properties at low flux density may be connected to the changing mixture of
radio-source populations. The depth of the present continuum and polarization
catalogues provides an opportunity to revisit this question over the
flux-density range in which the composition of the radio-source population
changes rapidly.

\begin{figure}
    \centering
    \includegraphics[width=0.96\columnwidth]
    {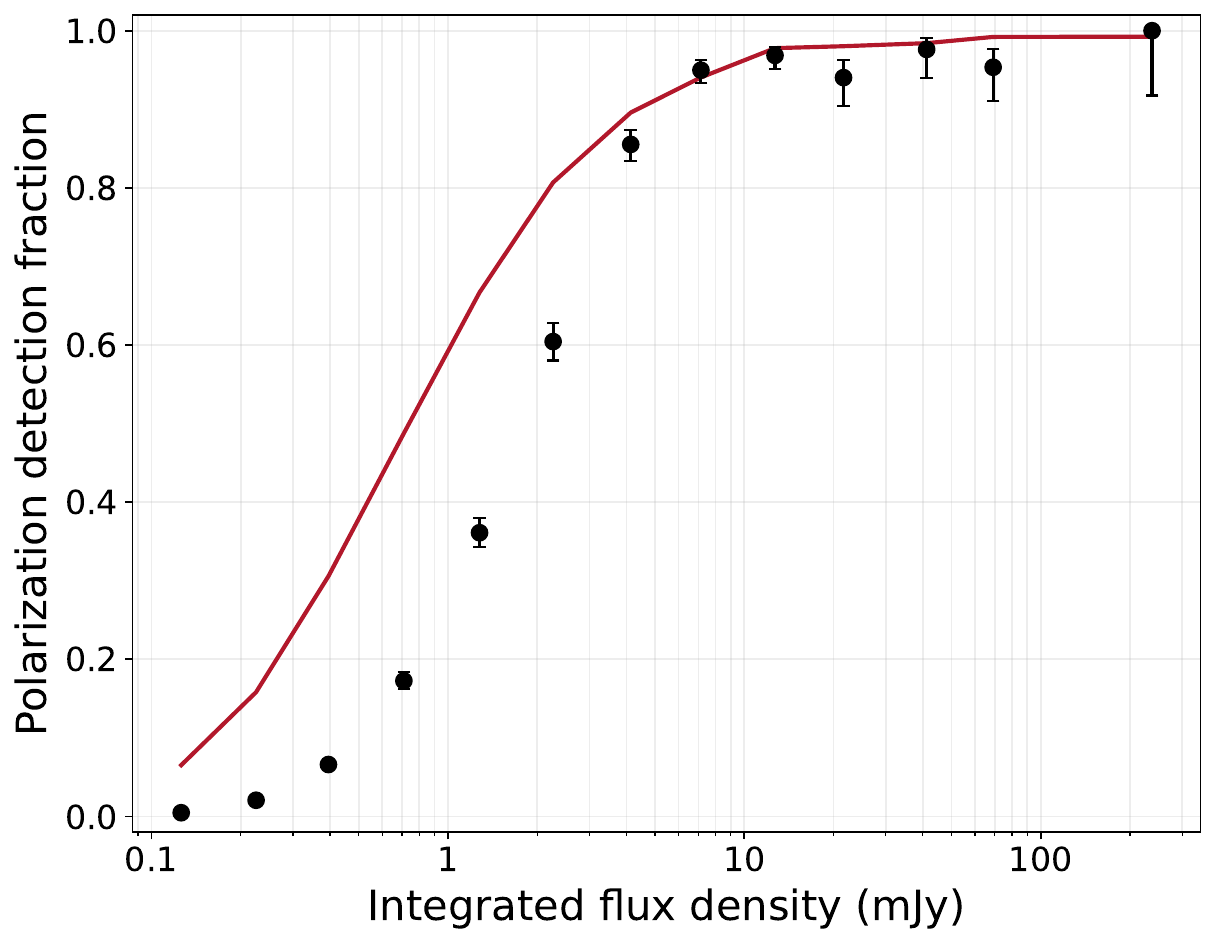}
    \caption{Observed polarization-detection fraction as a function of
    integrated flux density (points). The curve shows the predicted detection
    fraction obtained by applying a lognormal fit to the $p$ distribution
    measured for sources with $S_{\rm int}>10$\,mJy to all continuum sources.
    The bright-source model strongly overpredicts the number of polarization
    detections below a few mJy.}
    \label{fig:detect_fraction}
\end{figure}

The fraction of continuum sources detected in linear polarization decreases
with total-intensity flux density. The rate of this decrease depends on both
the polarization sensitivity and the underlying fractional-polarization
distribution. Figure~\ref{fig:detect_fraction} shows the fraction of continuum
sources detected in polarization as a function of integrated flux density.
Above approximately 10\,mJy, the polarization-detection rate is close to
100\%, and the observed fractional-polarization distribution is nearly
complete down to the adopted instrumental-leakage limit of $0.15\%$.

We adopt a lognormal distribution
\begin{equation}
f(p\mid\mu_p,\sigma_{\ln p})
=
\frac{1}{p\,\sigma_{\ln p}\sqrt{2\pi}}
\exp\left[
-\frac{\left(\ln p-\mu_p\right)^2}
{2\sigma_{\ln p}^{2}}
\right],
\label{eq:lognormal_p}
\end{equation}
as an empirical description of the fractional polarization of radio sources.
Here $\mu_p=\ln p_{\rm med}$, $p_{\rm med}$ is the median fractional
polarization, and $\sigma_{\ln p}$ is the logarithmic dispersion. 
\cite{Hales_2014} found that a lognormal distribution with median fractional polarization of 4\% provided a satisfactory description of the ATLAS 1.4-GHz data. Earlier NVSS measurements were described by a quasi-lognormal distribution \citep{Beck_2004}, while lognormal distributions have also been adopted in studies of compact radio sources at higher frequencies \citep{Bonavera_2017} and in recent LOFAR polarization source-count modelling \citep{Piras_2024}.

For sources
with $S_{\rm int}>10$\,mJy, we obtain
$p_{\rm med}=2.02\pm0.12\%$ and
$\sigma_{\ln p}=1.07\pm0.04$ at the median effective frequency of
1.115\,GHz. The median is consistent with, but slightly lower than, the
$p_{\rm med}\simeq2.1\%$ distribution adopted by
\citet{Beck_2004} for bright NVSS sources at1.40\,GHz and the
$p_{\rm med}=2.17\%$ inferred at 10\,mJy by the NVSS stacking analysis of
\citet{Stil_2014}.

To test whether this bright-source distribution also applies at lower flux
densities, we treated it as a fixed parent distribution,
$f_{\rm bright}(p)$, and applied it to every source in the full continuum
catalogue. For each source, we calculated an individual limiting fractional
polarization, $p_{{\rm lim},i}$, from its peak intensity, the noise measured in
a nearby off-source Faraday-depth spectrum, the polarized-intensity detection
criterion, and the $0.15\%$ leakage-rejection threshold. The probability of detecting source
$i$ is therefore the fraction of the assumed distribution above its individual
limit,
\begin{equation}
P_{{\rm det},i}
=
\int_{p_{{\rm lim},i}}^\infty
f_{\rm bright}(p)\,{\rm d}p.
\end{equation}
The predicted detection fraction in each integrated-flux bin is the average
of these probabilities over all $N$ sources in that bin,
\begin{equation}
f_{\rm det,model}
=
\frac{1}{N}
\sum_{i=1}^{N}
P_{{\rm det},i}.
\label{eq:model_detection_fraction}
\end{equation}
This prediction is shown by the solid curve in
Figure~\ref{fig:detect_fraction}.

The bright-source distribution reproduces the observed detection rate down to
approximately 8\,mJy but strongly overpredicts it at lower flux densities. At
$S_{\rm int}\simeq1.3$\,mJy, the predicted rate is approximately twice the
observed value, and the discrepancy increases toward still lower flux
densities.  
Integrating under the curve, the predicted number of polarized sources
with flux density above 100\,$\mu$Jy is 4677, compared to the actual number of 1756.  
The decline in the observed detection fraction therefore cannot be
explained by sensitivity alone. The faint-source population contains less
probability of $p$ above the polarization-detection limits than predicted by the
bright-source distribution.

We inferred the parent fractional-polarization distribution independently in
each integrated-flux bin using two observational constraints: the fraction of
continuum sources detected in polarization and the median fractional
polarization of the detected sources. The parent distribution was modelled as
a lognormal with median $p_{\rm med}$ and logarithmic width
$\sigma_{\ln p}$, as defined by Equation~\ref{eq:lognormal_p}. For any proposed
values of these parameters, the detection probability of each source was
calculated using its individual $p_{{\rm lim},i}$, and the predicted detection
fraction was obtained from Equation~\ref{eq:model_detection_fraction} using
the model distribution $f(p)$.

We represented the source-specific selection function by the step function
\begin{equation}
S_i(p)
=
H\left(p-p_{{\rm lim},i}\right),
\label{eq:p_selection}
\end{equation}
where $H$ is the Heaviside function. The fractional-polarization distribution
expected among the detected sources is then the parent distribution weighted
by the source-specific selection functions,
\begin{equation}
f_{\rm det}(p)
=
\frac{
f(p)\displaystyle\sum_{i=1}^{N}S_i(p)
}{
\displaystyle\sum_{i=1}^{N}P_{{\rm det},i}
}.
\label{eq:detected_p_distribution}
\end{equation}
The predicted median fractional polarization of the detections,
$\widetilde{p}_{\rm det,model}$, is the value satisfying
\begin{equation}
\int_0^{\widetilde{p}_{\rm det,model}}
f_{\rm det}(p)\,{\rm d}p
=
\frac{1}{2}.
\label{eq:detected_p_median}
\end{equation}
For the observed fractional polarizations we applied a bias
correction.  However, since the signal-to-noise is typically 6-8,
the bias correction is small, ranging from 0.86 to 1.0.  
The median value is 0.997. 

We varied $p_{\rm med}$ and $\sigma_{\ln p}$ until the model simultaneously
reproduced the observed polarization-detection fraction and the observed
median fractional polarization of the detections,
\begin{equation}
f_{\rm det,model}=f_{\rm det,obs},
\qquad
\widetilde{p}_{\rm det,model}
=
\widetilde{p}_{\rm det,obs}.
\label{eq:two_constraints}
\end{equation}
The detection fraction constrains the amount of probability in the parent
distribution above the individual source-detection limits, while the detected
median constrains the location of the observable high-polarization tail.
Uncertainties in $p_{\rm med}$ and $\sigma_{\ln p}$ were estimated by
bootstrap resampling the sources within each flux-density bin and repeating
the fit.

Because the model contains two fitted parameters and two observational
constraints, it reproduces the observed detection fraction and median detected
$p$ in each bin by construction. At the faintest flux densities, however, the
detection fraction is very small and $p_{\rm med}$ and $\sigma_{\ln p}$ become
strongly covariant: a lower median combined with a broader distribution can
produce the same detection fraction and detected median as a higher median
with a narrower distribution. Interpolation of the observed detection
fractions shows that the detection rate falls to 10\% at approximately
$S_{\rm int}=480\,\mu{\rm Jy}$. We therefore restricted the modelling to
sources with $S_{\rm int}>480\,\mu{\rm Jy}$, where the polarization-detection
fraction is above 10\%.

\begin{figure}
    \centering
    \includegraphics[width=0.96\columnwidth]
    {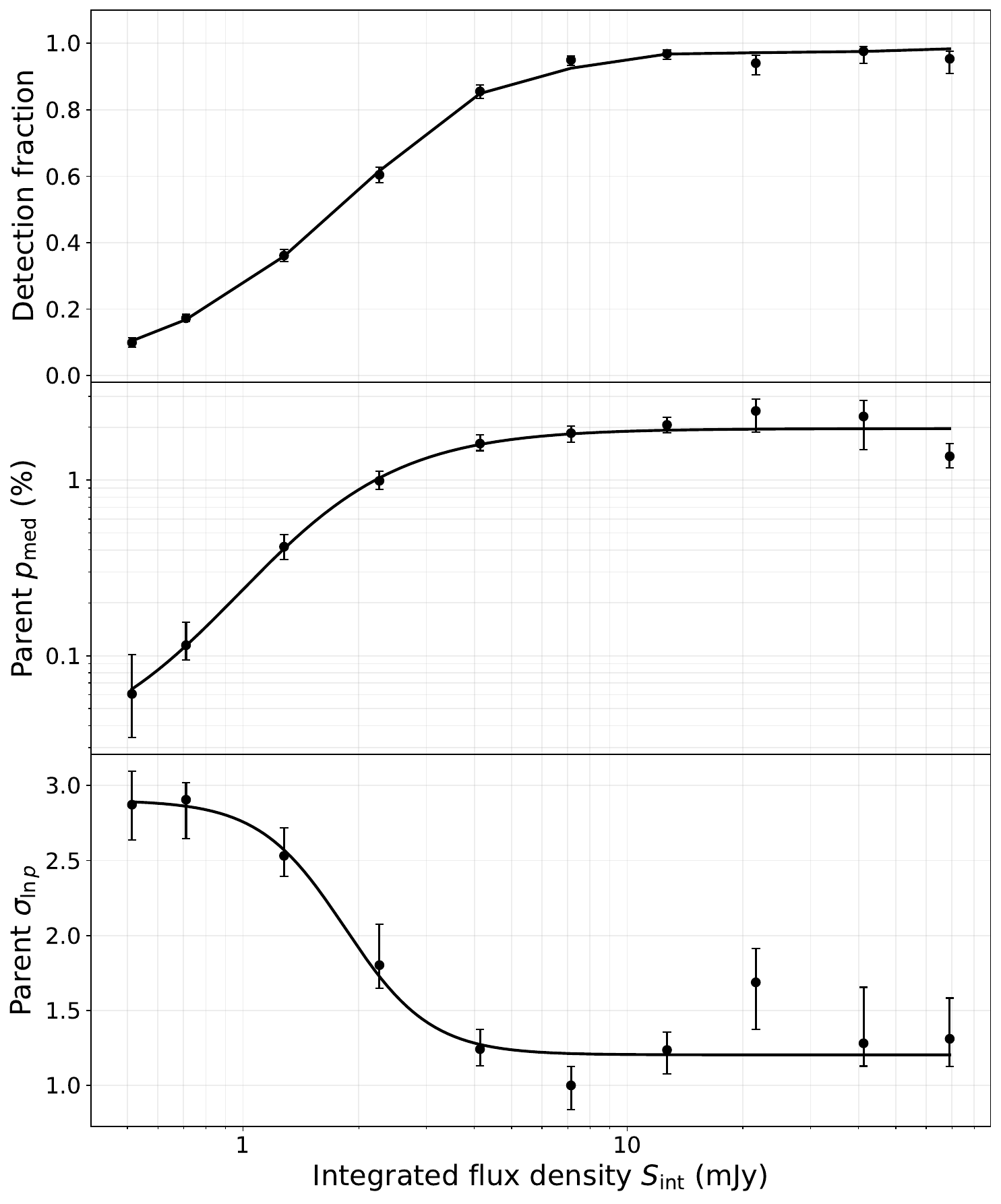}
    \caption{Results of modelling the flux-dependent parent
    fractional-polarization distribution. The top panel shows the observed
    polarization-detection fractions and the corresponding model prediction.
    The middle and bottom panels show the fitted values of $p_{\rm med}$ and
    $\sigma_{\ln p}$, respectively. The smooth curves are 
    sigmoid transition functions fitted to the parameter estimates.}
    \label{fig:p_models}
\end{figure}

Figure~\ref{fig:p_models} shows the fitted values of $p_{\rm med}$ and
$\sigma_{\ln p}$ in each flux-density bin. The results indicate a transition
beginning at a few mJy from the bright-source distribution to a population
with a lower parent median and a larger logarithmic dispersion. The transition
in $\sigma_{\ln p}$ is relatively sharp, increasing from approximately
$\sigma_{\ln p}\simeq1.1$ above 3\,mJy to
$\sigma_{\ln p}\simeq2.9$ below 1\,mJy. Over the same range,
$p_{\rm med}$ declines from approximately $2\%$ to approximately $0.1\%$.  
The results imply a faint-source
population in which most sources have lower fractional polarization than the bright-source population, but which also possesses a broad high-polarization tail.

A possible interpretation of this trend is suggested by
\citet{Johnston_2021}, who found that the median fractional polarization
at 1.4\,GHz decreases for sources smaller than approximately
$5^{\prime\prime}$. Their most compact sources have
$p_{\rm med}\lesssim1\%$, compared with values of approximately
$2$--$4\%$ for more extended sources.
They also found that the fractional-polarization distribution of their most compact sources could not be reproduced by a Gaussian distribution
and required a substantially stronger high-$p$ tail. This combination
of a low parent median and an extended high-polarization wing is
qualitatively similar to the distribution inferred for our faint
population.

The established statistical relation between flux density and angular
size provides further support for associating our faint,
low-$p_{\rm med}$ population with small-angular-size sources. At
1.4\,GHz, the median angular size is commonly parameterized as
\[
\theta_{\rm med}\simeq2^{\prime\prime}
\left(\frac{S_{1.4}}{{\rm mJy}}\right)^{0.3}
\]
\citep{Windhorst_1990}. This relation gives
$\theta_{\rm med}\simeq5^{\prime\prime}$ at
$S_{1.4}\simeq20$\,mJy and predicts progressively smaller median sizes
at lower flux densities. Observations indicate that this trend extends
into at least the sub-mJy regime: \citet{Bondi_2003} measured a median
size of approximately $1.8^{\prime\prime}$ for sources between
$0.4$ and $1$\,mJy

These results place the previously reported increase in the fractional
polarization of detected faint sources in a different context. Above
approximately 5\,mJy, we find $p_{\rm med}\simeq1.8$--$2.1\%$,
consistent with values reported for bright sources
\citep[e.g.][]{Beck_2004,Stil_2014}. The stacking analysis of
\citet{Stil_2014} inferred a gradual increase in median fractional
polarization toward lower flux density, but our results indicate that
this trend does not continue into the sub-mJy population. Below a few
mJy, the parent median decreases even though the median fractional
polarization of the detected sources increases. The fractional
polarizations of our faint detections, with typical values of $5$--$7\%$, are comparable to the median value of
$5.8\%$ reported for the detection-selected 1.4-GHz Lockman Hole
sample of \citet{Berger_2021} with flux density below 4\,mJy. 
The increase in fractional polarization among detected faint sources is
primarily a consequence of selection from the high-$p$ tail
of an increasingly broad parent distribution, rather than an increase
in the typical fractional polarization of the complete population.

\subsection{Spectral properties}

Equation~\ref{eqn:specfit} was used to fit the total intensity spectrum for all sources to derive an internal spectral index as well as the 
spectral curvature. 
For polarization detections additionally a polarization spectral index, $\beta$ 
is calculated by fitting a power law $p(\lambda) \propto \lambda^{\beta}$ to the percent polarization $p(\lambda)$.

The fractional polarization in each channel, $j$, was corrected for polarization bias using $\sigma_{qu,j}$ 
\begin{equation}
A_j = q_j^2 + u_j^2 - \sigma_{qu,j}^2,
\qquad
p_{{\rm corr},j} = \operatorname{sgn}(A_j)\sqrt{|A_j|},
\end{equation}
Negative bias corrected values were retained.  
Before fitting, the
biased-corrected channel values of $p$ were averaged into five equally spaced frequency bins. 
Sources with $\beta$<0 are "depolarized" with lower
fractional polarization at lower frequencies.  This
behaviour is generally attributed to disordered magnetic fields or to internal or external Faraday depolarization.  
An overview
of spectral models of depolarization processes can be found in \cite{Farnes_2014},
who compiled and modelled the polarized spectral energy distributions derived from 
the literature for 951 strong sources.  The polarized flux limit of the \cite{Farnes_2014} is based on the NVSS RM catalogue \citep{Taylor_2009},
about 3\,mJy at 1400\,MHz.  
sources with $\beta > 0$ are so-called ''repolarized''
sources, with fractional polarization increasing at longer wavelengths.

\begin{figure}
    \centering
    \includegraphics[width=0.96\columnwidth]{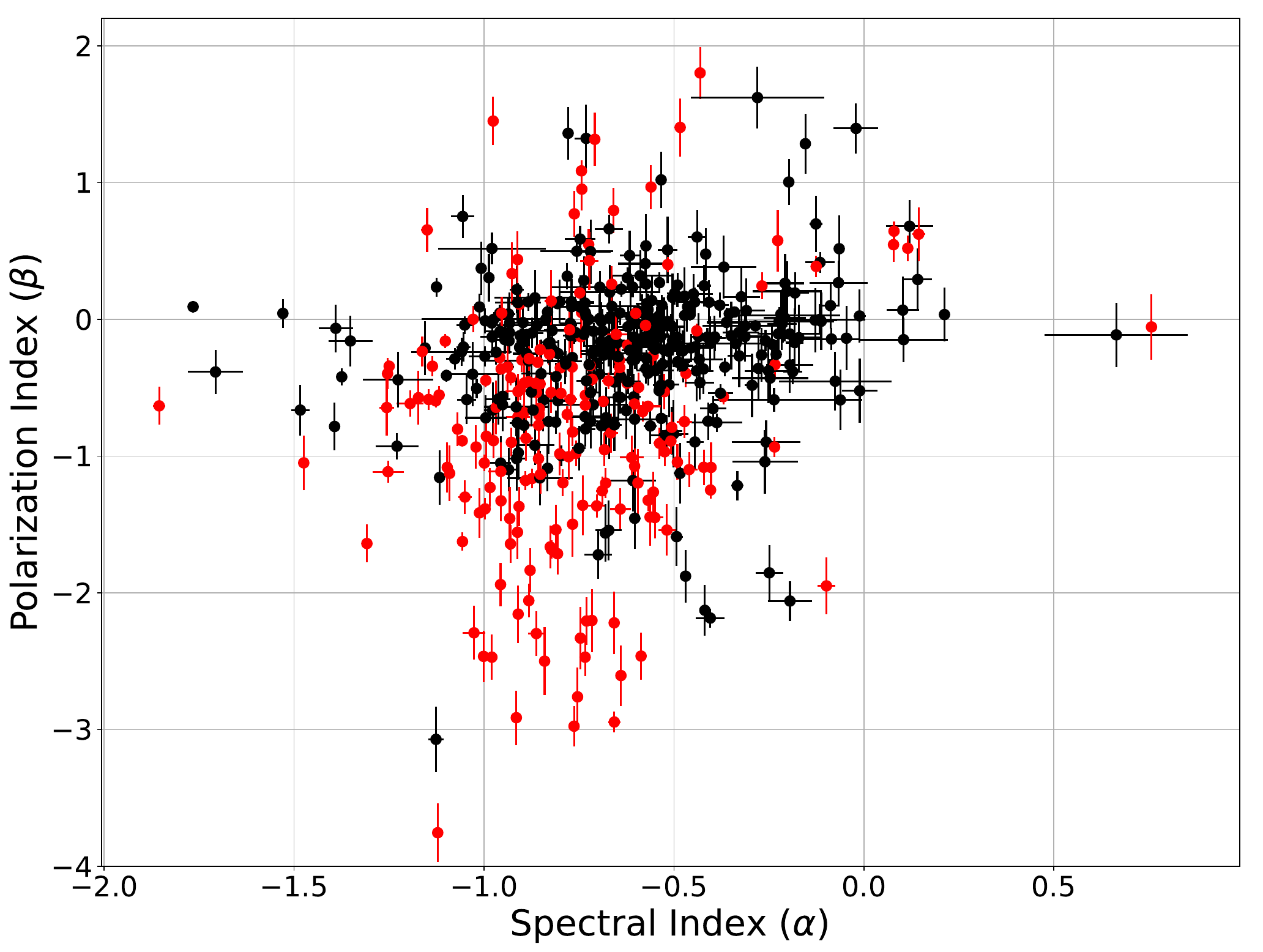}
    \caption{Total intensity spectral index $\alpha$ versus fractional polarization spectral
    index, $\beta$ for polarized sources with error on both indices less than 0.25.
    Red dots correspond to objects with class C Faraday depth spectra.}
    \label{fig:alpha_beta}
\end{figure}

In Figure~\ref{fig:alpha_beta} we plot $\beta$ versus the total intensity spectral index $\alpha$ for 556 polarized sources for which the 1$\sigma$ error on both $\alpha$ and
$\beta$ is less than 0.25. 
The red dots in the Figure correspond to sources with Faraday depth spectrum class C.
The Figure shows a similar result to the findings of \cite{Farnes_2014} 
and \cite{Taylor_2024}.  There is a general trend of stronger depolarization toward
sources with more negative total intensity spectral index.  
The relationship between $\alpha$ and $\beta$ emphasizes the conclusion that the cause of 
depolarization and repolarization are intrinsic properties of the emitting sources or their environments.

Very negative polarization indices (significant depolarization) is almost exclusive to sources with $\alpha < -0.5$, and is
dominated by Faraday complex sources.  
Repolarization is observed for 25\% of the sources, with the fraction increasing for objects with flatter spectral index.
For sources with $\alpha > -0.5$, 37\% show repolarization.
While Faraday complexity is seen in all quadrants of the plot, 
they are far more common at $\alpha < -0.5$ and $\beta < 0$.
Of the class C sources in the plot, 84\% are in this quadrant.
Strongly depolarized sources ($\beta < -1$) are almost all complex.  More weakly depolarized sources (-1 > $\beta > 0$) are a mixture of S and C sources.  sources with flat spectral indices ($\alpha > -0.5$) are almost all simple.

\begin{figure}
    \centering
    \includegraphics[width=0.96\columnwidth]{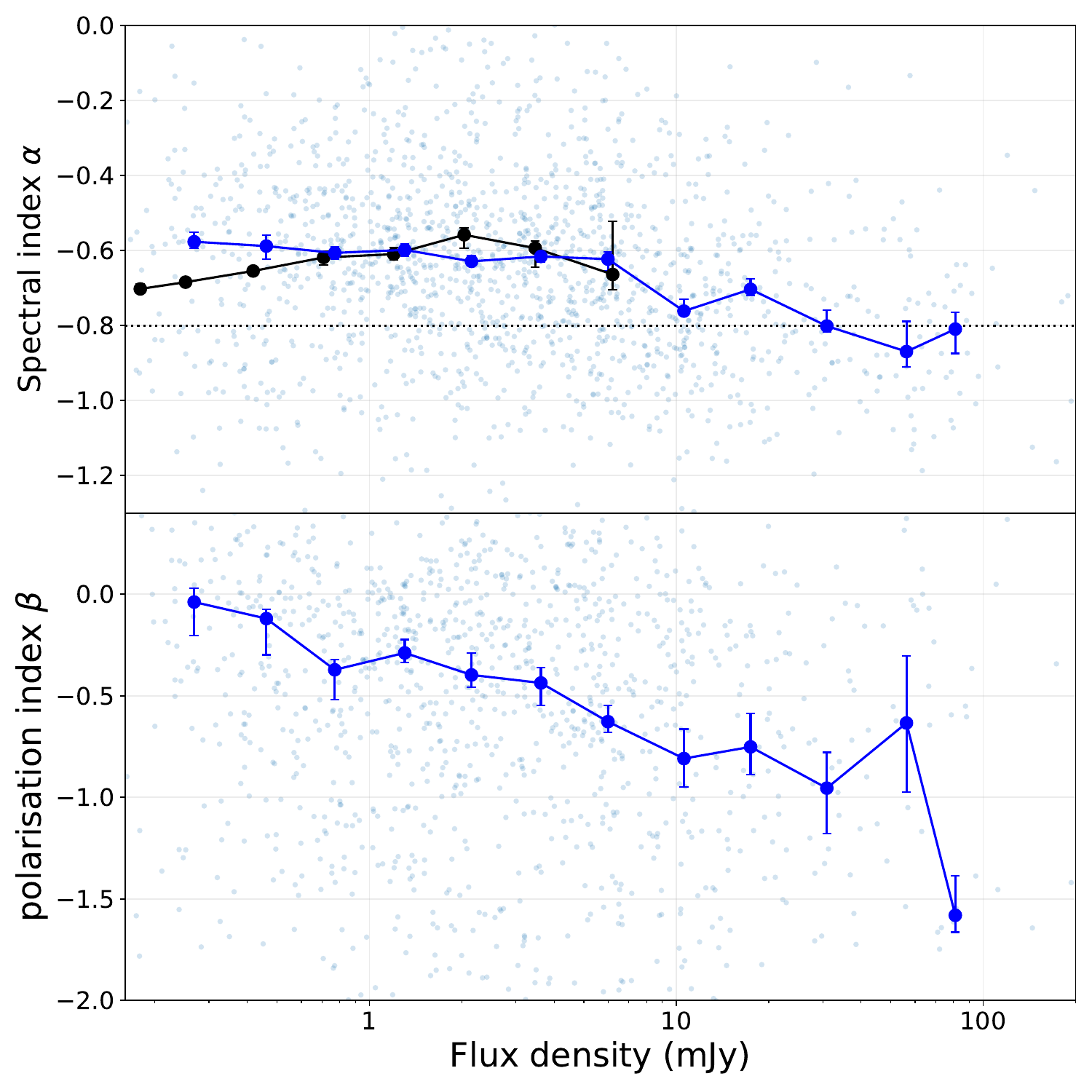}
    \caption{The in-band spectral index, $\alpha$, (top panel) and the polarization index, $\beta$, (bottom panel) as a function of flux density. The data points 
    and lines are binned median values with errors.  sources detected in polarization are shown in blue.  The black data in the top panel are sources that have no detected polarized emission. The background
    data points are values for individual polarized sources.}
    \label{fig:alpha_beta_flux}
\end{figure}

The polarization index, $\beta$, is also a function of flux density. 
The bottom panel of Figure~\ref{fig:alpha_beta_flux} shows that
$\beta$ increases with decreasing flux, from $\beta \sim -1$ above 10\,mJy  to $\beta$ approaching zero at few hundred $\mu$Jy.  
The detected polarized
sources become progressively less depolarized with decreasing flux 
density, indicating that at low flux density the detected 
sources sample the low depolarization, high $p$ portion of the
underlying population of polarized sources.

We tested whether the spectral noise could generate the observed $\beta$–flux-density relation using injection/recovery simulations based on 1,331 extracted spectra from both fields. We injected populations with constant \(\beta=0\) or \(-1\), testing both a fixed fractional polarization of 2\% and a broad distribution of fractional polarizations, and added channel-dependent Gaussian noise matched to the measured $QU$ RMS. Applying the same wavelength binning, bias correction and spectral fitting, recovered faint-minus-bright differences in median $\beta$ between $-0.03$ and $0.00$, compared with the observed $+0.67$. 

The top panel of Figure~\ref{fig:alpha_beta_flux} shows the 
dependence of the in-band
total-intensity spectral index, $\alpha$, on integrated flux density for sources brighter than
$100\,\mu{\rm Jy}$ for polarized sources and for sources that
are not detected as polarized. 
The data for undetected sources begins at $\sim$10\,mJy as
nearly all sources above 10\,mJy are detected as 
polarized. 
Both detected and undetected sources initially
show the spectral flattening toward lower flux density reported in
previous studies \citep[e.g.][]{Bondi_2007,Lal_2025,Kolwa_2026}. The
polarized sources continue to flatten gradually, reaching
$\alpha\simeq-0.6$ at approximately $0.2$\,mJy. The undetected
sources instead reach a maximum of $\alpha\simeq-0.55$ near
$2$\,mJy and then re-steepen approximately linearly with $\log S$ to
$\alpha\simeq-0.7$ at $0.2$\,mJy.

A similar faint-end re-steepening was reported by
\citet{Bondi_2007}, who attributed it to an increasing contribution
from star-forming galaxies. This interpretation is consistent with
\citet{An_2024}, who found that the spectra of star-forming galaxies
are relatively flat below approximately 1\,GHz but steepen toward the
optically thin synchrotron regime at higher frequencies. Since the
present measurements span 0.88--1.51\,GHz, an increasing contribution
from star-forming galaxies could therefore explain the re-steepening of
the unpolarized population. The absence of a corresponding turnover
among the polarized sources suggests that the faint polarized
sample retains a different population mix and remains preferentially
associated with AGN-related radio emission.

\begin{figure}
    \centering
    \includegraphics[width=0.96\columnwidth]{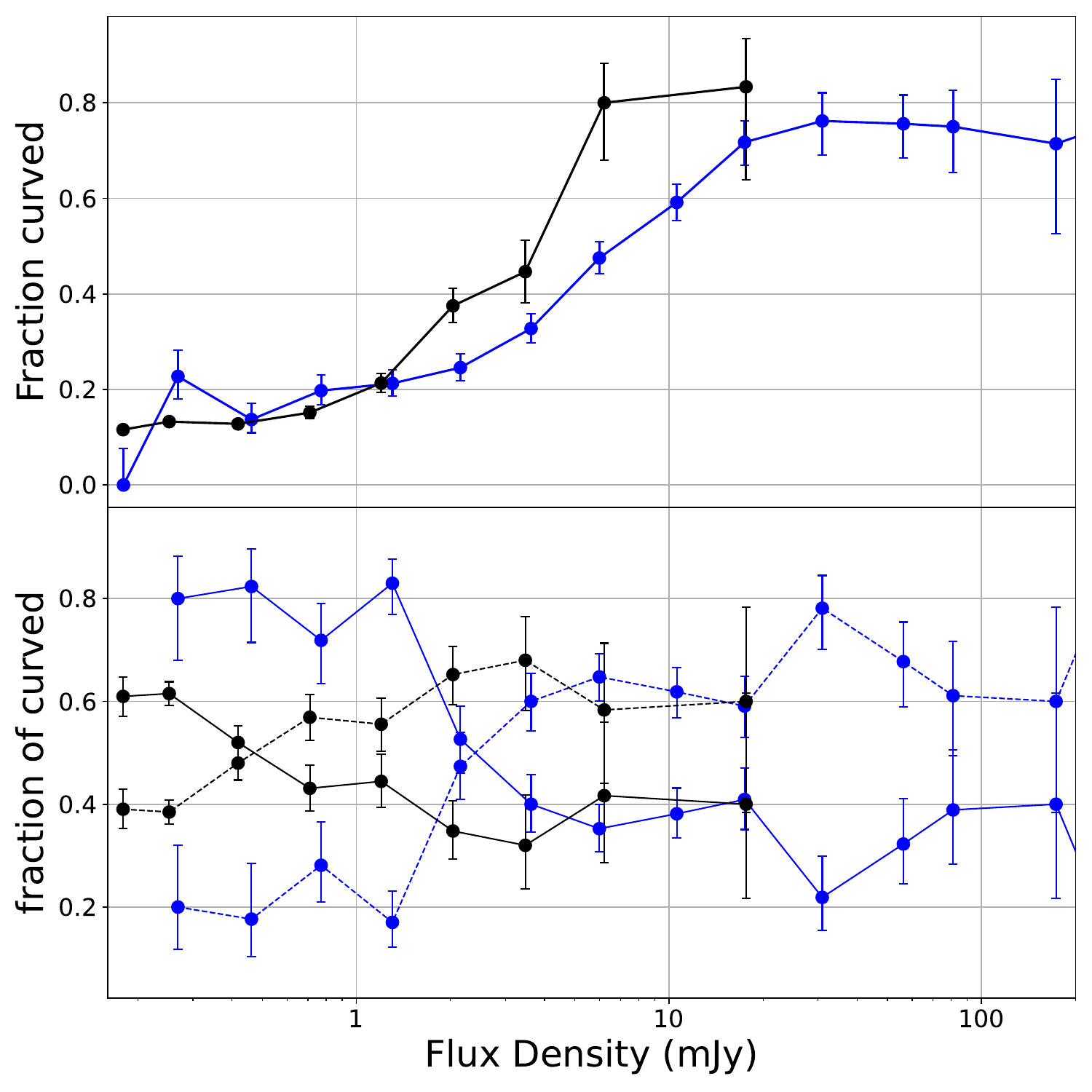}
    \caption{Spectral curvature for sources detected in polarization
(blue) and sources not detected in polarization (black). The
upper panel shows the fraction of sources with significant
curvature, $|\kappa|>3\sigma_{\kappa}$. The lower panel shows, among the
significantly curved sources, the fractions with positive
(solid lines) and negative (dashed lines) curvature.}
    \label{fig:curvature}
\end{figure}

The sources detected in polarization and the undetected source are
also distinguished in spectral curvature. 
Figure~\ref{fig:curvature} shows the spectral curvature properties for
the detected and undetected sources.  
Figure~\ref{fig:curvature} includes only sources that have significant curvature measurements, for which we
require $|\kappa| > 3\sigma_{\kappa}$.
As shown in the top panel, the fraction of sources with significant spectral curvature decreases toward lower flux density in both the polarization detections  and in the undetected populations, consistent with the decreasing sensitivity to curvature in fainter sources. Above approximately \(2\,\mathrm{mJy}\), however, curved spectra are more common among sources without detected polarized emission. 

The bottom panel of Figure~\ref{fig:curvature} show, for the
significant curvature detections, the fraction 
of the curved spectra from the top panel that have positive 
and negative curvature. 
At flux densities above approximately 5\,mJy, the relative numbers of significantly curved spectra with $\kappa>0$ and $\kappa<0$ are broadly similar for components with and without detected polarized emission. However, toward lower flux densities, the polarized population changes rapidly and becomes dominated by positive curvature below approximately 2\,mJy. The sources not detected in polarization show a transition in the same direction, but it begins at a lower flux density, is more gradual and has a smaller amplitude. In our spectral parametrization, $\kappa>0$ corresponds to flattening toward higher frequencies. Its prevalence among faint polarized sources may therefore indicate increasingly complex or multi-component spectra, potentially arising from a flatter-spectrum compact polarized source combined with steeper extended emission. 

The weaker transition among sources not detected in polarization may partly reflect polarization incompleteness. The low flux density sample will contain polarized sources whose polarized flux falls below the detection threshold. Such sources would mix the spectral properties of the polarization-detected population into the polarization non-detections, producing a weaker and more gradual increase in the fraction with
$\kappa>0$.

\subsection{Faraday Depth Distributions}
\label{sec: faraday structure}

\begin{figure}
    \centering
    \includegraphics[width=0.96\columnwidth]{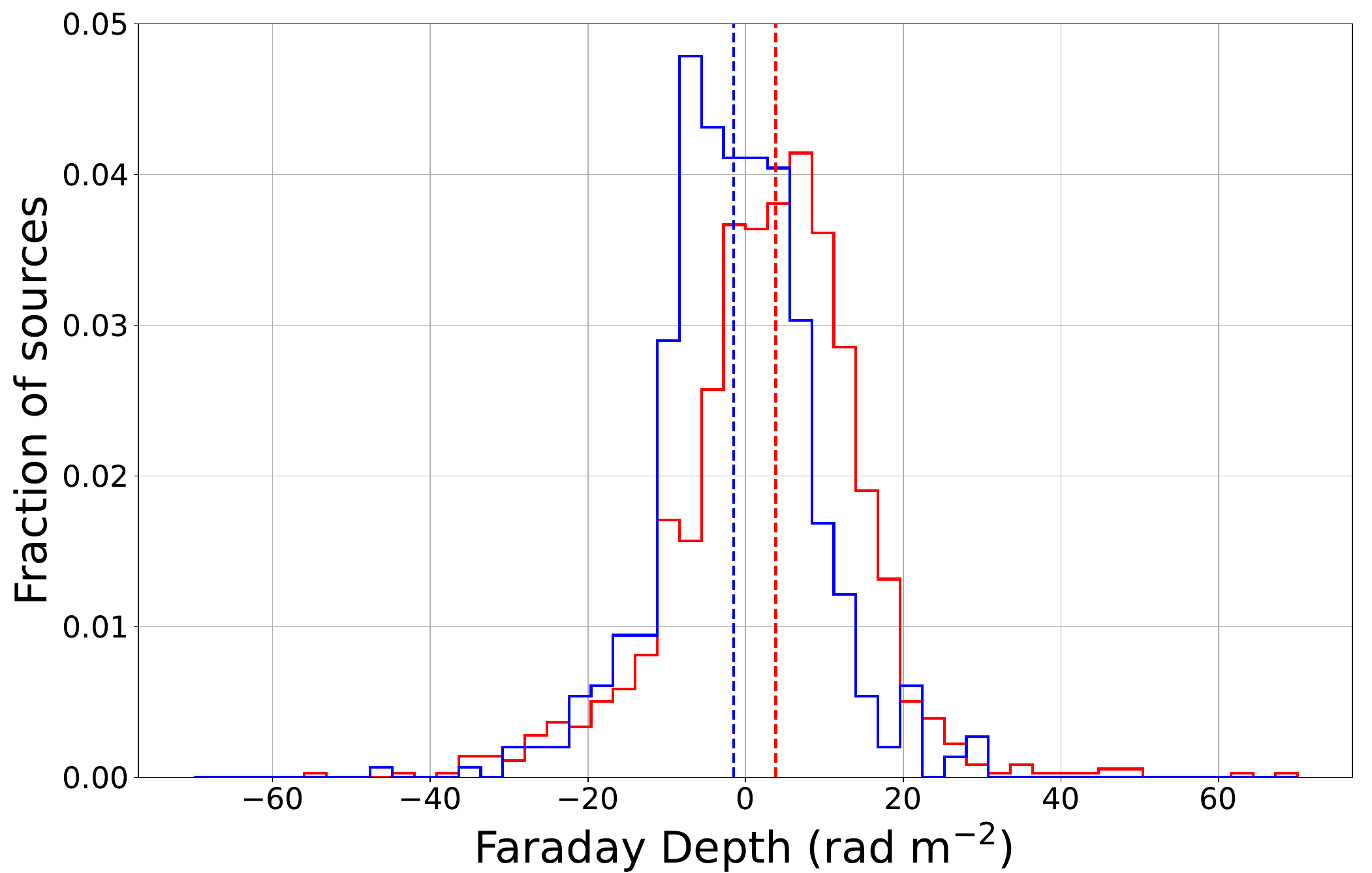}
    \caption{The distribution of Faraday depths of the main Faraday component for
    polarized sources in XMM-LSS (red) and COSMOS (blue).  Median values are shown
    by the dotted vertical lines.}
    \label{fig:fd_distributions}
\end{figure}

Figure~\ref{fig:fd_distributions} shows the distribution of Faraday depth of
the dominant Faraday depth spectral component for all of the polarized sources in
the COSMOS and XMM-LSS fields.  The median value of the COSMOS 
Faraday depth is -1.5 rad\,m$^{-2}$, with a standard deviation 15.8 rad\,m$^{-2}$.
For XMM-LSS the median is larger, at 3.8 rad\,m$^{-2}$,
with a similar standard deviation of 14.5 rad\,m$^{-2}$.

\begin{figure*}
    \centering
    \includegraphics[width=0.96\textwidth]{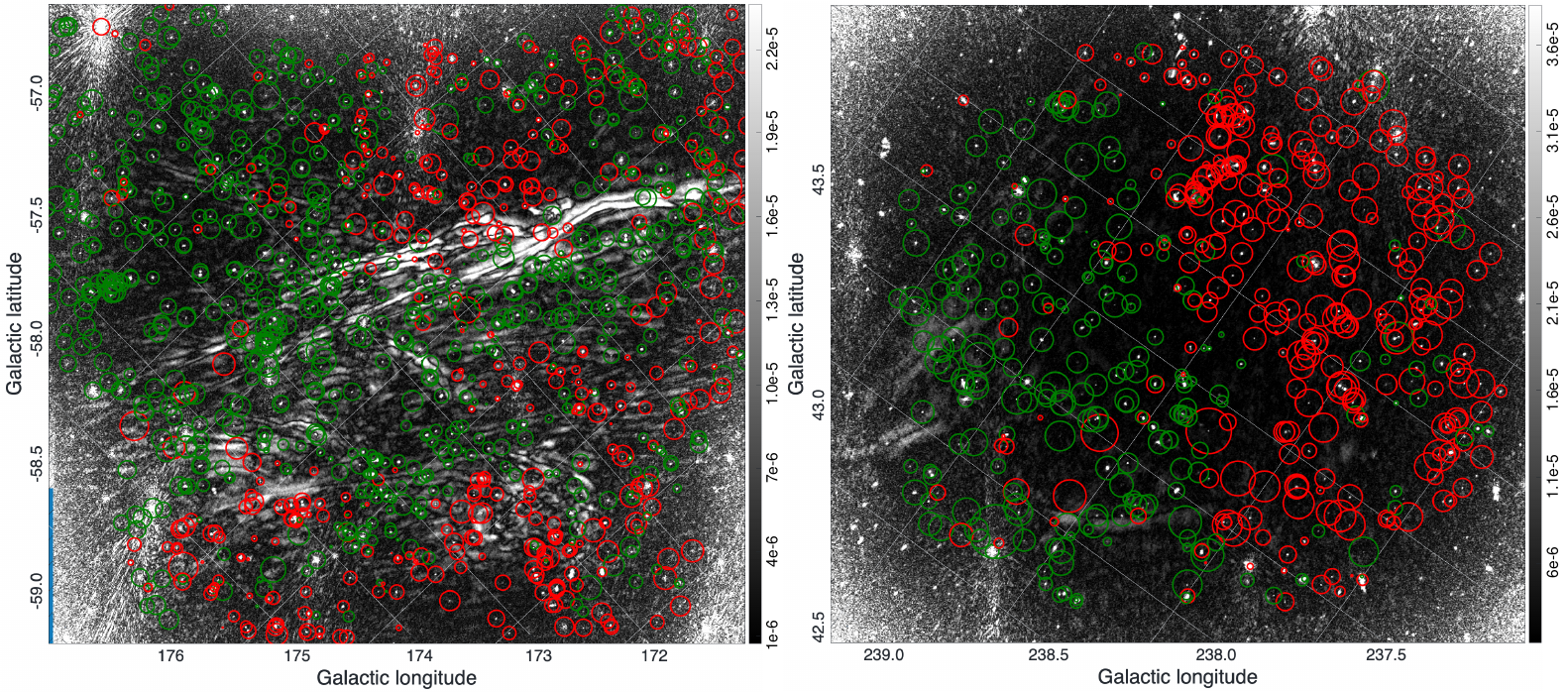}
    \caption{The robust = +0.4 MT-MFS images for XMM-LSS (left) and COSMOS (right) with the radio source Faraday depths  superposed as circles.  The size of the circle is proportional to 
    the logarithm of the amplitude of the RM.  Red circles indicate negative RM and green positive RM.  The coordinate grid shows Galactic coordinates. The polarized intensity grey-scale range is from $\sim2-30$\,$\mu$Jy\,beam$^{-1}$.}
    \label{fig:fd_on_images}
\end{figure*}

\begin{figure}
    \centering
    \includegraphics[width=\columnwidth]{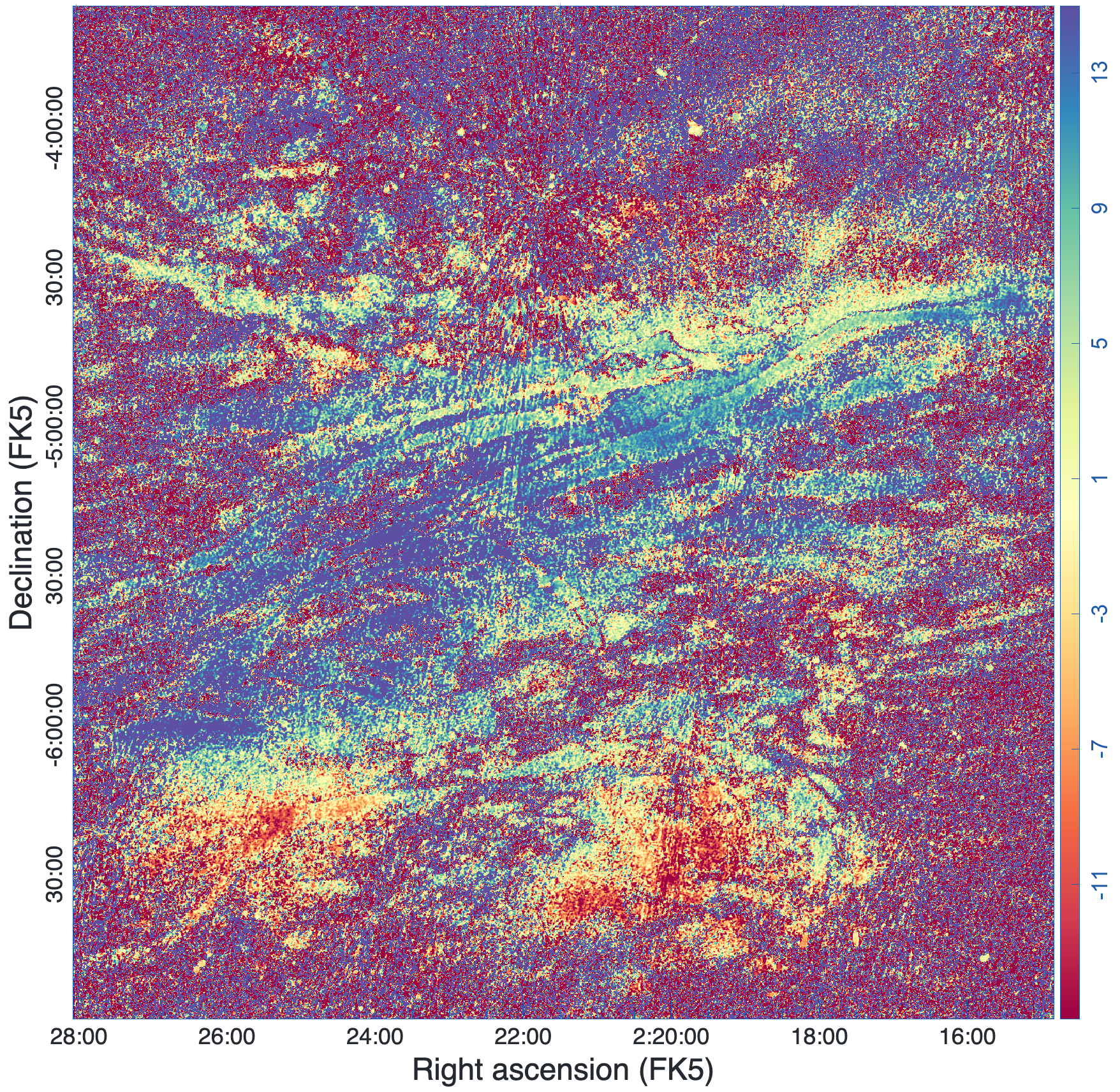}
    \caption{An image of the RM of Peak polarized intensity from RM synthesis of the robust 0.0 spectral cube of XMM-LSS. 
    The Faraday depth of the foreground diffuse emission is shown as colour from -15 (red) to +15 (blue) rad\,m$^{-2}$.  
    }
    \label{fig:diffuse_fd_XMMLSS}
\end{figure}

Since the $1\sigma$ error on the source Faraday depths  is typically $\sim$1 rad~m$^{-2}$, the scatter in the distributions is
astrophysical, arising from both Galactic and extragalactic contributions. In Figure~\ref{fig:fd_on_images} we show the distribution of Faraday depths of the extragalactic background sources 
on the robust 0.4  polarized intensity images for XMM-LSS and COSMOS in Galactic coordinates. The Faraday
depths, or RMs, of the sources are indicated by circles. Negative RM (magnetic field pointing away from the
observer is red, and positive RM (magnetic field pointing toward
the observer) is green. 

\begin{figure}
    \centering
    \includegraphics[width=0.96\columnwidth]{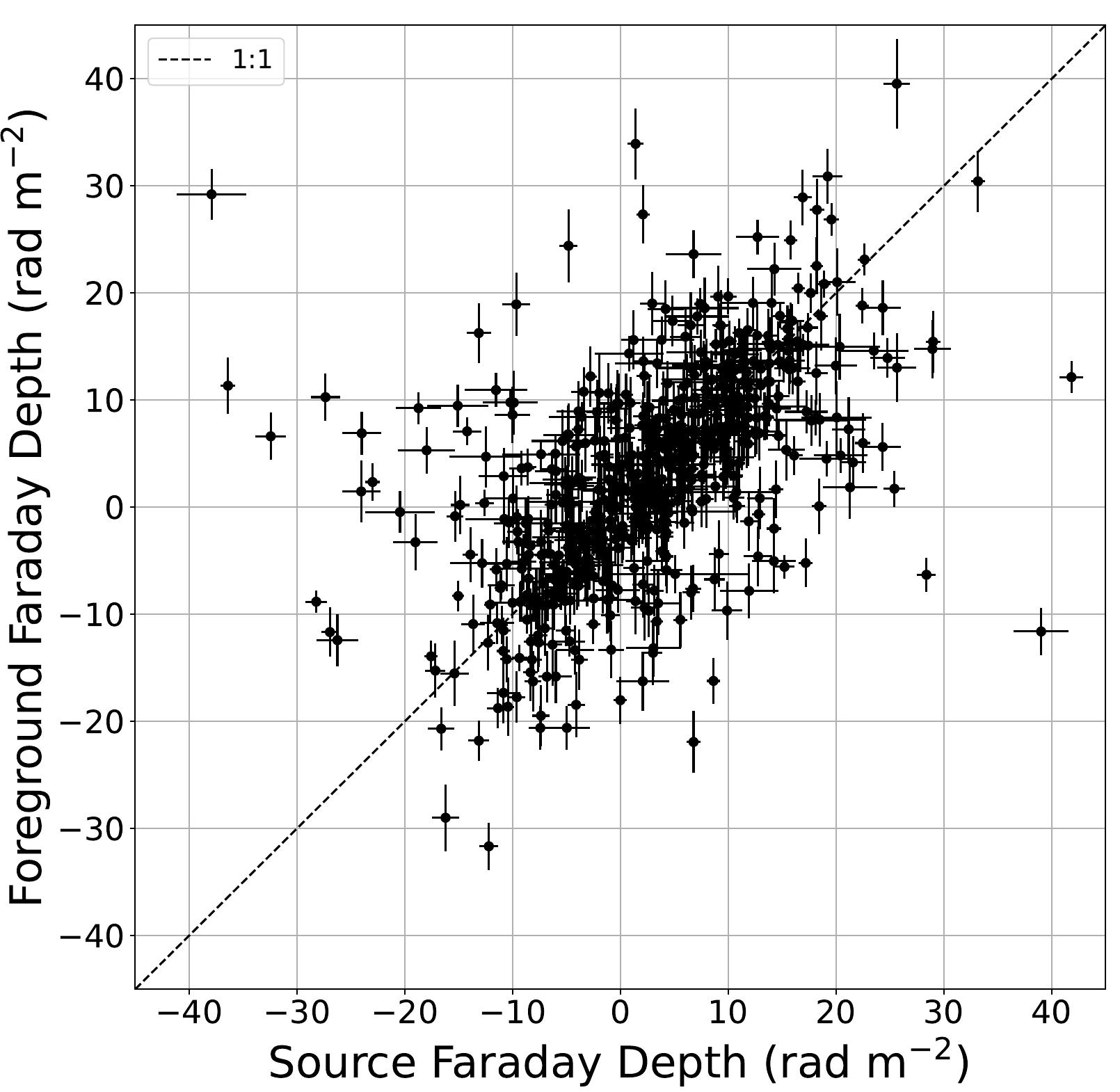}
    \caption{The observed Faraday depths of the radio sources plotted
    against the Faraday depth of the "foreground" measured from the diffuse emission in the annulus around each source.  The dashed line is not a fit, it is the 1:1 line.
    The Galactic synchrotron emission rotated by the foreground screen is mostly behind the screen, since the RM of the diffuse emission is the same as the RM of the background sources
    }
    \label{fig:fd_bkgd}
\end{figure}

For comparison Figure~\ref{fig:diffuse_fd_XMMLSS} shows
the Faraday depth of the peak polarized intensity for XMM-LSS from RM synthesis of the robust 0.0 spectral cube.
The spatial structure in the observed Faraday depths of the
background sources is reproduced in the Faraday
depth of the diffuse foreground.
The foreground Faraday depth can be attributed to the
Faraday rotation of the smooth ``background'' polarized Galactic 
synchrotron emission by the same Faraday screen encountered by the extragalactic sources.
This is
further demonstrated in Figure~\ref{fig:fd_bkgd}, which shows
the RMs of radio sources 
plotted against the RM of the diffuse "foreground" around 546 sources from XMM-LSS and COSMOS.  
The "foreground" RM is measured from Rotation Measure
synthesis of the spectrum of the mean $Q,U$ intensity in the
annulus around each source. Sources are included in 
Figure~\ref{fig:fd_bkgd} if the foreground polarization
is detected a signal-to-noise greater than eight.
The foreground and background Faraday depths are 
well correlated with a slope of unity, shown as the
dotted line in the Figure.

For the source RMs, both fields show striking structure in sign, indicating reversals in the magnetic field on degree scales.
In XMM-LSS complex structure is seen, with at least two
reversals.  One reversal is coincident with the strong
filamentary structure in polarized intensity. The second
reversal of source RMs, at the bottom of the field, has no obvious filamentary
structure, but is also seen in the diffuse foreground.
The COSMOS field is bisected by a single reversal. 
While there are distinct structures in polarized intensity in COSMOS at the low Galactic latitude edge of the field, there is no detectable diffuse polarized emission associated with the reversal.

\subsection{Foreground-subtracted Faraday depths}
Figure~\ref{fig:fd_bkgd} indicates that the observed Faraday
depths are dominated by Faraday rotation in the foreground
Galactic ISM. 
We estimate the foreground contribution for each source, by measuring the median Faraday depth of its 10 nearest neighbour sources; this assumes that the extragalactic contributions for the neighbours is uncorrelated. 
However, since the polarization catalogue is for
polarized "components", there will be close pairs 
that belong to  multi-component radio galaxies.
The angular correlation function of such radio components is known to
be dominated by multiple component sources on scales below 
$\sim$0.1$^{\circ}$ \citep{Blake_2002}.  \cite{Wilman_2003} found
that this extends to the sub-mJy sources in the Bo\"otes field.
To explore the impact of multi-component objects on the
properties of nearby pairs in the polarization catalogue, we
examined the statistic of nearest neighbours.

\begin{figure}
    \centering
    \includegraphics[width=0.96\columnwidth]{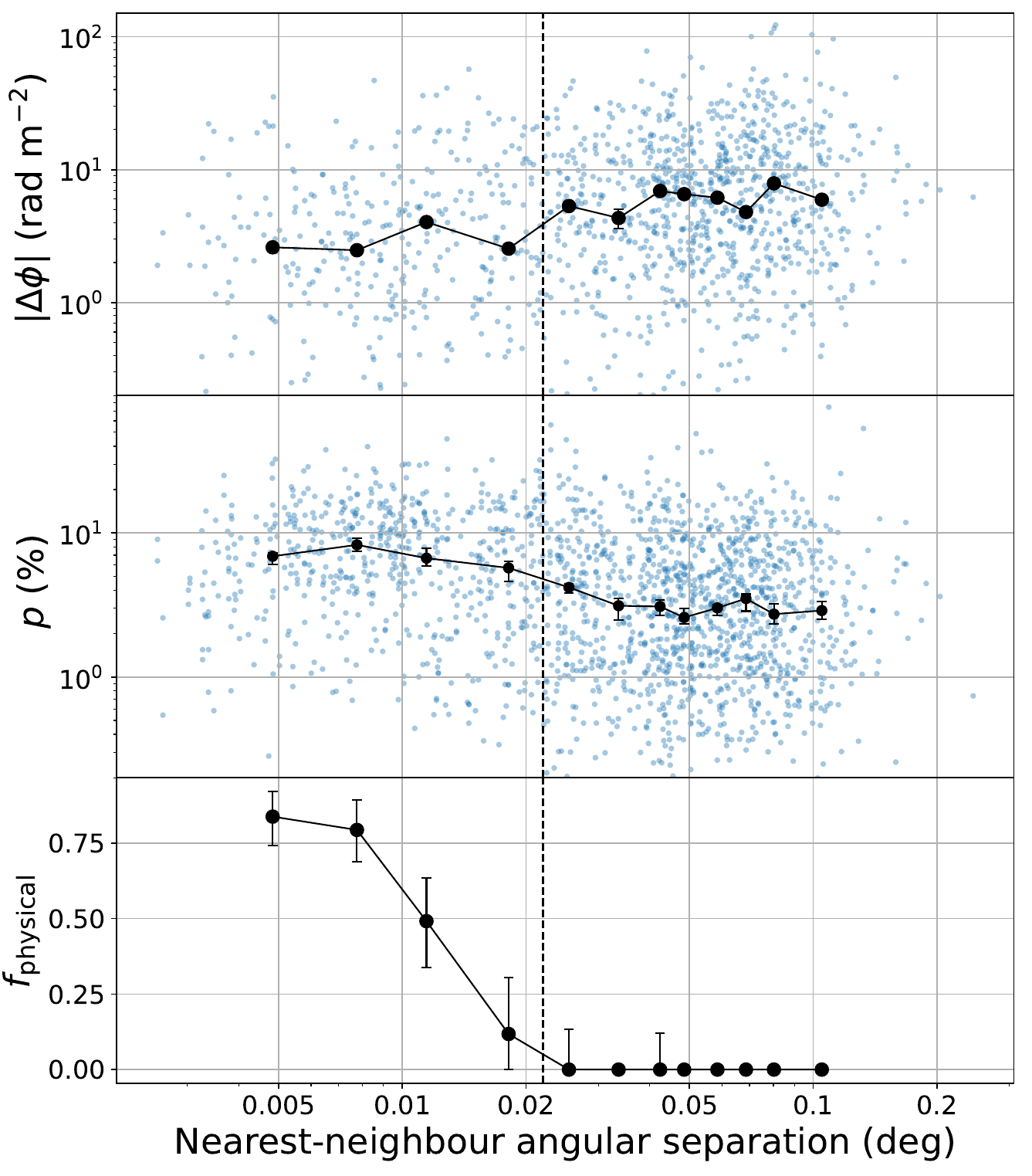}
    \caption{polarization properties of the sources as a function of angular separation to their nearest neighbour.  The top panel shows the absolute value of the difference in Faraday depth.  Blue points are individual sources, the black dots are equal source number binned medians with errors. The
    central panel shows the fractional polarization.  The bottom 
    panel shows the statistical estimate of the fraction of objects in physically associated pairs.  The vertical dashed
    line is at $\theta_b = 0.022^{\circ}$.
    }
    \label{fig:nearest_neighbours}
\end{figure}

To quantify the statistic of nearest neighbour separations in
the absence of multi-component sources, we create 5000 bootstrapped catalogues by randomizing the coordinates. 
We then binned the data to derive the expected number random
nearest-neighbour pairs, $N_{\rm random}$, in angular separations bins, and calculated the fraction of physical pairs 
\begin{equation}
f_{\rm physical} = \biggl ( \frac{N_{\rm observed} -  N_{\rm random}}{N_{\rm observed}} \biggr ),
\end{equation}
as well as 95\% confidence intervals from the randomized 
catalogues.
The result is shown in the bottom panel of 
Figure~\ref{fig:nearest_neighbours}.  There is a sharp
transition to an excess of close pairs at
angular separations $\theta \lesssim 0.02^{\circ}$.  

The vertical dashed line in the Figure at 
$\theta_b = 0.022^{\circ}$
marks the transition between primarily physically associated pairs at low separations and random pairs at high separations. Below $0.01^{\circ}$ the excess fraction is 80\%.
Integrating the statistical nearest-neighbour excess above random out to $\theta = 0.03^{\circ}$ gives approximately \(341\) catalogue components, or \(19\%\) of the sample, associated with physical multi-component systems. If these systems are predominantly doubles, this corresponds to approximately \(170\) unique physical pairs.

This angular separation boundary also marks  transitions in the magnitude of the difference in Faraday depth of the nearest neighbour, $|\Delta\phi|$, and of the fractional polarization of the source, $p$, shown in the upper and central panels of Figure~\ref{fig:nearest_neighbours}. 
Below $\theta_b$ the median fractional polarization is higher
and the median $\Delta\phi$ is lower.
In the random regime the mean value of $|\Delta\phi|(\theta>\theta_b) = 6.0 \pm 0.38$
rad\,m$^{-2}$, compared to $|\Delta\phi|(\theta<\theta_b) = 2.9 \pm 0.32$ rad\,m$^{-2}$.  For
fractional polarization the mean values are
$p(\theta<\theta_b) = 6.9 \pm 0.46$\% and $p(\theta > \theta_b) =3.1 \pm 0.16$\%.  Components of multi-component radio
galaxies are thus more highly polarized than the general
population of single component sources. 
Low fractional polarization is rare
among the physical pairs.
The smaller difference in $|\Delta\phi|$ 
below $\theta_b$ likely arises both from a shared local Faraday environment and less variation in the Galactic foregrounds at the smaller scales.

\begin{figure}
    \centering
    \includegraphics[width=0.96\columnwidth]{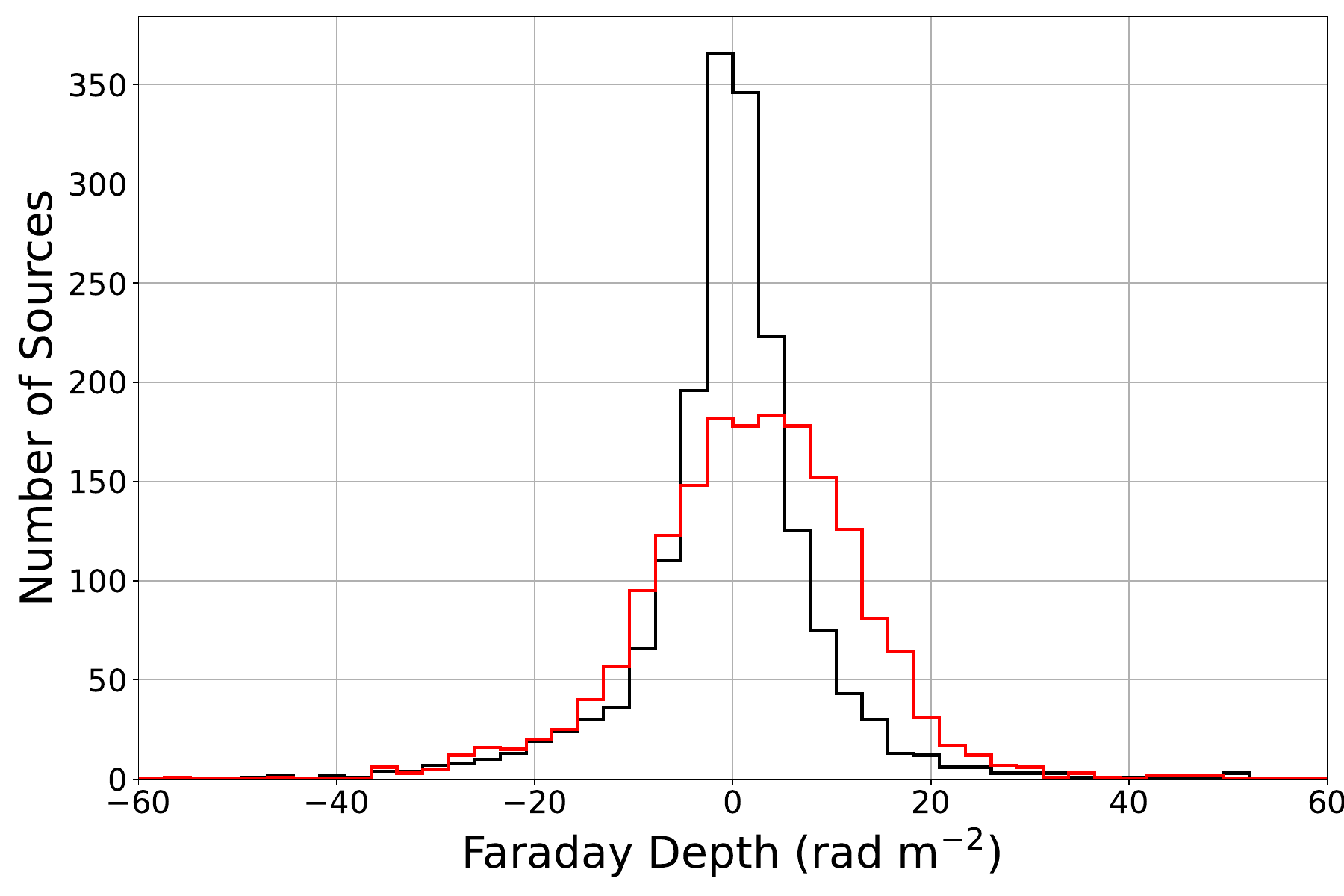}
    \caption{The distribution of the observed Faraday depths for the sources, $\phi_{\rm obs}$, in red and for the foreground-subtracted residual, $\phi_{\rm s}$ (black).}
    \label{fig:delta_distribution}
\end{figure}

We now turn to estimating and removing the Galactic foreground using the Faraday depths of their neighbours.  To avoid the correlation between physical pairs, we derive
an estimate of the foreground Faraday depth for each source, $\phi_{\rm f}$,
using the median Faraday depth of its 10 nearest neighbours
with separation greater than $\theta_b$.
The median angular separation to the 10 neighbours 
is 0.13$^{\circ}$.  The distribution of foreground subtracted Faraday depths 
$\Delta\phi_{\rm s} = \phi_{\rm obs} - \phi_{\rm f}$
is shown in comparison to the distribution of $\phi_{\rm obs}$ in Figure~~\ref{fig:delta_distribution}. 
The distribution has a narrow central peak with
lower-level wings extending to several 10's of rad\,m$^{-2}$.
The median of the $\phi_{\rm s}$ distribution is consistent with zero, $-0.03\pm 0.4$\,rad\,m$^{-2}$, and the 
standard deviation corrected for the error variance is $\sigma_{\Delta\phi} = 13.5 \pm 0.2$\,rad\,m$^{-2}$.  

\cite{Schnitzeler_2010} used the Galactic latitude dependence
of the NVSS RMs \citep{Taylor_2009} to estimate
the dispersion of the extragalactic Faraday depths at $\sim$6\,rad~m$^{-2}$.
From a probabilistic deconstruction of the Galactic and extragalactic contributions \cite{Oppermann_2015} deduced an upper limit on the dispersion of extragalactic Faraday depths of  
7.2\,rad~m$^{-2}$.
Our RMS $\Delta\phi$ is much larger than these estimates. 
It is similar, however, to the value of $14.9\pm0.4$\,rad~m$^{-2}$
found by \cite{Vernstrom_2019} for the RMS of the difference in RM of close random pairs in the NVSS.
\cite{Vernstrom_2019} also found that the dispersion in the RM difference between nearby random pair is larger for pairs
that have lower minimum fractional polarization.
\begin{figure}
    \centering
    \includegraphics[width=0.96\columnwidth]{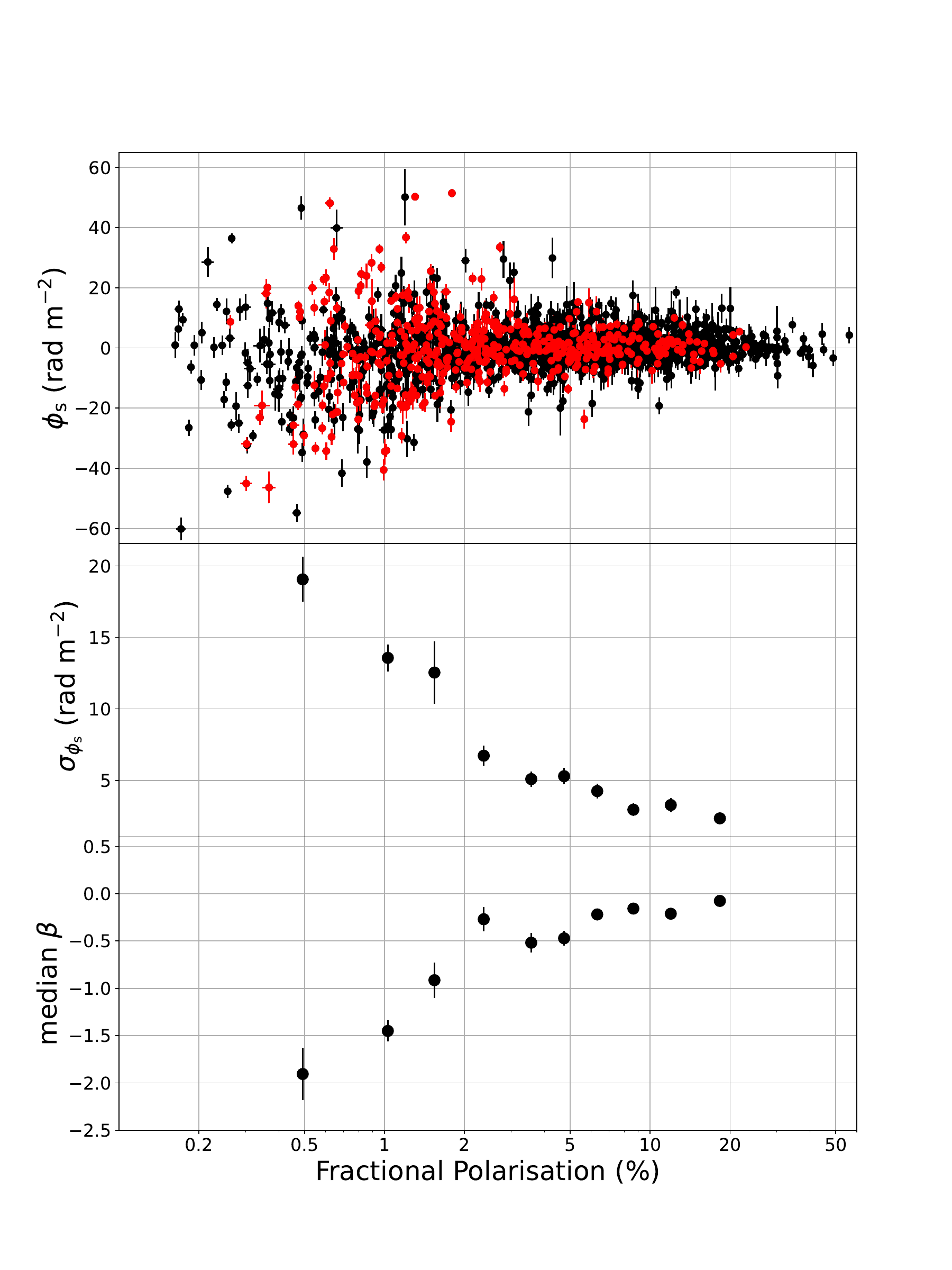}
    \caption{Variation of Faraday properties with
    fractional polarization $p$. The top panel shows  $\phi_{\rm s}$ versus $p$. Red dots are sources with Faraday class C.
    The scatter in $\phi_{\rm s}$
    increases with decreasing fractional polarization. The central panel shows binned, error-corrected RMS dispersion
    in $\phi_{\rm s}$.  The bottom panel shows the median
    value of the polarization spectral index, $\beta$ in each RMS bin.
    }
    \label{fig:delta_RMS}
\end{figure}

The difference between the various estimates of Faraday dispersion are likely related to the distribution of fractional polarizations in the samples. There is a strong dependence of the dispersion of $\phi_{\rm s}$ on the fractional polarization in our data. 
Figure~\ref{fig:delta_RMS} shows in the top panel a plot of $\phi_{\rm s}$ versus fractional polarization. 
Red symbols correspond to sources with Faraday depth spectral 
class 'C'.
The scatter in
$\phi_{\rm s}$ increases markedly with decreasing fractional polarization,
independent of the Faraday complexity classification.  
This scatter is quantified in the central panel of the
Figure, which shows binned values of $\sigma_{\phi_{\rm s}}$,
the RMS of $\phi_{\rm s}$,
corrected for the variance from the errors. 
The value of $\sigma_{\phi_{\rm s}}$ increases
from an average of 2.7\,rad~m$^{-2}$ for $p >  10\% $ to 
19\,rad~m$^{-2}$ at $p =0.5$\%. 
Few sources with $p < 1\%$ contribute to the narrow peak in the distribution of $\phi_{\rm s}$ (Figure~\ref{fig:delta_distribution}).
The average dispersion for sources with
$p > 1\%$ is 6.3\,rad\,m$^{-2}$, similar
to the values reported by \cite{Schnitzeler_2010} and \cite{Oppermann_2015}.

Residual instrumental leakage may contribute to the increased RM scatter at low fractional polarization in Fig.~20. \citet{Ma_2019} showed that off-axis instrumental polarization can perturb NVSS RMs, particularly for sources with low fractional polarization. To assess the magnitude of this effect in our data, we injected noiseless polarized signals at the positions of detected polarized sources and added a residual with the frequency dependence of the nominal complex $Q/I + iU/I$ leakage model, scaled to an unweighted mean amplitude of $0.1\%$ of Stokes $I$ across the retained frequency channels. This amplitude was motivated by the residual leakage shown in Fig.~4 and discussed in Section~4.2: the residuals are generally below $0.1$--$0.2\%$ of Stokes $I$ across the band, with RMS scatter of $0.11\%$ in $Q/I$ and $0.065\%$ in $U/I$. Relative to matched injections without leakage, the RMS shifts in recovered RM were approximately 3.6, 1.4, and 0.7 rad m$^{-2}$ at injected fractional polarizations of $0.2\%$, $0.5\%$, and $1.0\%$, respectively. These shifts are much smaller than the observed RM scatter in Fig.~20.  The residual leakage at the assumed level can contribute a small amount to the scatter at low fractional polarization but cannot to account for its full magnitude.

The bottom panel of Figure~\ref{fig:delta_RMS} shows
the median value of the polarization spectral index, $\beta$, in
each bin.  At high fractional polarization $\beta$ is 
close to zero, indicating very little depolarization.
The median $\beta$ grows more negative with decreasing
$p$, reaching a minimum value of about $-2$. Both relations have a
a steeper slope when $p \lesssim 2\%$.

The low fractional polarization sources
can thus be attributed to strong wavelength-dependent depolarization.
The correlation between polarization spectral index, $\beta$ and
spectral index, $\alpha$ in Figure~\ref{fig:alpha_beta}
implies that the media creating the 
depolarization and the variance in $\phi_{\rm s}$ 
are intrinsic to the source.

In addition to the work of \citet{Vernstrom_2019} mentioned earlier,
an anti-correlation between the dispersion of residual 
RM and fractional polarization has been found in previous work. \citet{Bernet_2012} reported a higher scatter for sources less than 3.2\% polarized at 21 cm.  \cite{Malik_2020}
compared the distributions of RM for sight lines with and without Mg\,II absorbers and found an anti-correlation between RM scatter and fractional polarization. \citet{Vanderwoude_2024} found a large difference in RM scatter between sub-samples selected by $p< 3\%$ and $p>3\%$. \citet{Stil_2025} reported an anti-correlation between RM scatter and fractional polarization in models of depolarization by a foreground screen that contains structure on a range of scales.

The MIGHTEE polarization DR1 data reveal remarkable detail in the relation between depolarization and dispersion in residual RM, in part because the dense RM grid allows for a more accurate subtraction of the Galactic foreground RM, and in part because of the large high sensitivity sample of high-latitude sources 
over fields of several degrees. Further studies will exploit these data to improve our understanding and optimisation of scatter in the RM grid \citep{Rudnick_2019}, as well as the intrinsic scatter in source Faraday depth.

\subsubsection{Depolarization Models}
The relationship between fractional polarization and its wavelength dependence provides a means of comparing depolarization mechanisms. We consider four models: external Faraday dispersion from a random screen, a spatially correlated external screen, internal random Faraday dispersion, and differential Faraday rotation within a uniform emitting slab.

The local polarization spectral index is
\begin{equation}
    \beta
    \equiv
    \frac{d\ln p}{d\ln\lambda}.
\end{equation}
For an external Faraday screen containing many statistically independent sight lines, the external Faraday-dispersion law is
\begin{equation}
\frac{p}{p_0}=\exp(-2\sigma_{\rm RM}^{2}\lambda^{4}),
\end{equation}
where \(p_0\) is the fractional polarization at zero wavelength and \(\sigma_{\rm RM}^{2}\) is the variance in Faraday depth across the emitting region. Defining
\begin{equation}
x=2\sigma_{\rm RM}^{2}\lambda^{4},
\end{equation}
gives
\begin{equation}
\beta_{\rm ext}=-4x
              =4\ln\left(\frac{p}{p_0}\right).
\end{equation}
Thus the spectrum becomes progressively steeper as the depolarization increases, with \(\beta_{\rm ext}\rightarrow-\infty\) as \(p/p_0\rightarrow0\).

Tribble (1991) showed that the external Burn law does not describe the observed polarization amplitude when neighbouring sight lines have correlated Faraday depths. For a uniform source, a Gaussian effective beam, and an Faraday depth structure function that increases quadratically before saturating, the ensemble mean-square fractional polarization is
\begin{equation}
\biggl (\frac{p}{p_0} \biggr )^2
=
\frac{1-\exp[-(a+b)]}{1+b/a}
+\exp[-(a+b)],
\end{equation}
where
\begin{equation}
a=\frac{s_0^{2}}{2t^{2}},
\qquad
b=4\sigma_{\rm RM}^{2}\lambda^{4}.
\end{equation}
Here \(s_0\) is the characteristic RM correlation scale and \(t\) describes the effective beam or source-sampling scale.

When \(b\gg1\) and \(b/a\gg1\),
\begin{equation}
\biggl (\frac{p}{p_0} \biggr )\simeq\left(\frac{a}{b}\right)^{1/2}.
\end{equation}
For wavelength-independent \(a\), this gives
\begin{equation}
\biggl (\frac{p}{p_0} \biggr )\propto\lambda^{-2},
\qquad
\beta_{\rm cs}\rightarrow-2.
\end{equation}

For internal Faraday dispersion, synchrotron-emitting and Faraday-rotating material are mixed. In the case with random Faraday rotation but no coherent internal Faraday depth, the Burn law is
\begin{equation}
\frac{p}{p_0}=\frac{1-\exp(-x)}{x}.
\end{equation}
The corresponding local spectral index is
\begin{equation}
\beta_{\rm int}
=4\left[\frac{x}{\exp(x)-1}-1\right].
\end{equation}
In the strong-depolarization limit,
\begin{equation}
x\gg1,\qquad
\frac{p}{p_0}\simeq\frac{1}{x},
\qquad
\beta_{\rm int}\rightarrow-4.
\end{equation}

In the opposite case of a uniform internal synchrotron-emitting and Faraday-rotating slab with a coherent line-of-sight magnetic field and negligible random Faraday dispersion, the fractional polarization is
\begin{equation}
\biggl (\frac{p}{p_0} \biggr ) =
\frac{\sin y}{y}
\exp\left[2i\left(\chi_0+\frac{y}{2}\right)\right],
\qquad
y=\phi\lambda^{2},
\end{equation}
where \(\phi\) is the total Faraday depth through the slab and \(\chi_0\) is the intrinsic polarization angle. The fractional polarization amplitude is therefore
\begin{equation}
\frac{p}{p_0}
=
\left|\frac{\sin y}{y}\right|,
\end{equation}
with local spectral index
\begin{equation}
\beta_{\rm slab}
=
2\left(y\cot y-1\right)
\end{equation}
away from the polarization nulls.

Unlike the purely dispersive internal model, the uniform slab exhibits successive depolarization and repolarization lobes. Their envelope decreases as \(\lambda^{-2}\), but the local spectral index does not tend to a constant value of \(-2\). Instead, it varies across each lobe and is undefined at the nulls. The sign changes of the sinc factor also produce \(90^\circ\) changes in polarization angle across the nulls, where the amplitude vanishes.

The two internal models are limiting cases of
\begin{equation}
\frac{p}{p_0}
=
e^{2i\chi_0}\frac{1-\exp(-S)}{S},
\qquad
S=2\sigma_{\rm RM}^{2}\lambda^{4}-2i\phi\lambda^{2}.
\end{equation}
Setting \(\phi=0\) gives the purely dispersive internal model, while setting \(\sigma_{\rm RM}=0\) gives the uniform slab. More general internal configurations can contain both contributions.

To estimate the level of depolarization in any bin
in Figure~\ref{fig:delta_RMS} requires knowledge of
$p_0$.
At higher frequencies, where Faraday depolarization is generally
weaker, compact-source samples have median fractional
polarizations of approximately \(2\)--\(3\%\) and mean values of
approximately \(3.5\)--\(5\%\)
\citep{Battye_2011,Tucci_2012,Bonavera_2017}.
For comparison, the polarized sources 
in this work with nearest neighbour distance
greater than $\theta_b$ have median fractional polarization of $p_{\rm med}=3.1\pm0.15$\%.  As seen in Figure~\ref{fig:nearest_neighbours}, these sources are the primary contribution to sources with low $p$.

Taking a value of $p_{0,med}$ within the range of
the observed high frequency values, we adopt $p_{0,med}$ = 4\%. For the lowest bin in 
Figure~\ref{fig:delta_RMS}, a representative value of
$p/p_0$ is then 0.125. he external Burn model then predicts \(x\simeq2.08\) and a local index \(\beta_{\rm ext}\simeq-8.32\). The purely dispersive internal model gives \(x\simeq8\) and \(\beta_{\rm int}\simeq-3.99\). In the correlated-screen approximation with \(\exp[-(a+b)]\) negligible, \(D_{\rm cs}=0.125\) gives \(b/a\simeq63\), and
$\beta_{\rm cs}\simeq-1.97.$
For the uniform slab on its first lobe, the same amplitude ratio occurs at \(|y|\simeq2.786\), giving a local index \(\beta_{\rm slab}\simeq-17.0\). Solutions on subsequent lobes have different slopes, and a finite-band fit may sample both declining and rising parts of the spectrum.

The observed values of $\beta$ in Figure~\ref{fig:delta_RMS} 
show a decreasing trend with decreasing fractional polarisation, to a value in  the lowest $p$ bin of $\beta_{\mathrm obs} = -1.90 \pm 0.27$.  
This behavour is in good agreement with the strong-depolarization behaviour of the correlated external-screen model.
At the representative amplitude ratio adopted here, the other three models predict substantially steeper local slopes for the purely dispersive cases and the first slab lobe. 
Changing the assumed median $p_0$ between 3.5\% and 6\% does not change this result.  
The data therefore support depolarization as described by the Tribble formulation of correlated or partially resolved RM structure in an
external screen as the dominant depolarization mechanism.  The broad correlation between $\alpha$ and $\beta$ (Figure~\ref{fig:alpha_beta}) suggests that the depolarizing screen is associated with the radio source or its immediate environment.

\begin{figure*}
    \centering
    \includegraphics[width=0.96\textwidth]{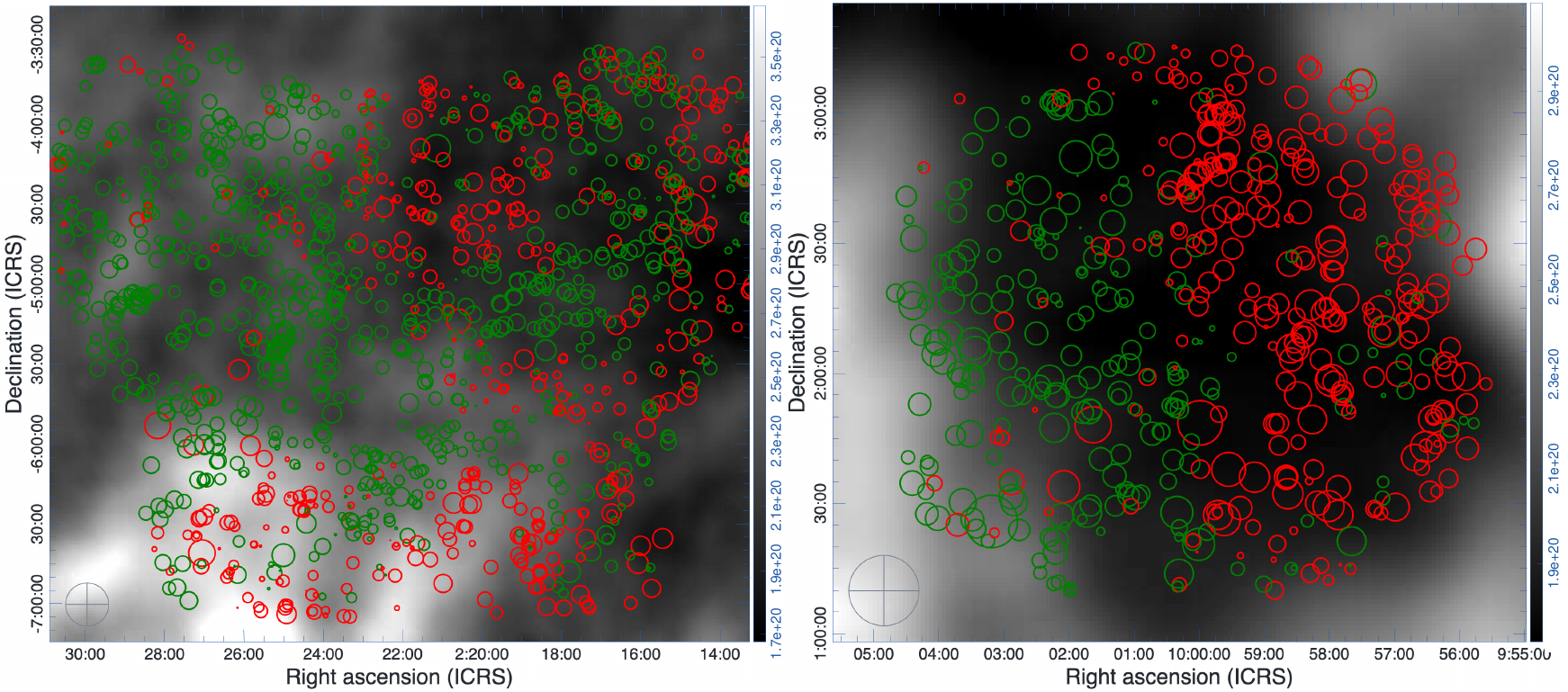}
    \caption{RMs in the XMM-LSS field (left) and COSMOS field (right) on HI4PI atomic hydrogen column density. }
    \label{fig:HI}
\end{figure*}

\begin{figure*}
    \centering
    \includegraphics[width=0.96\textwidth]{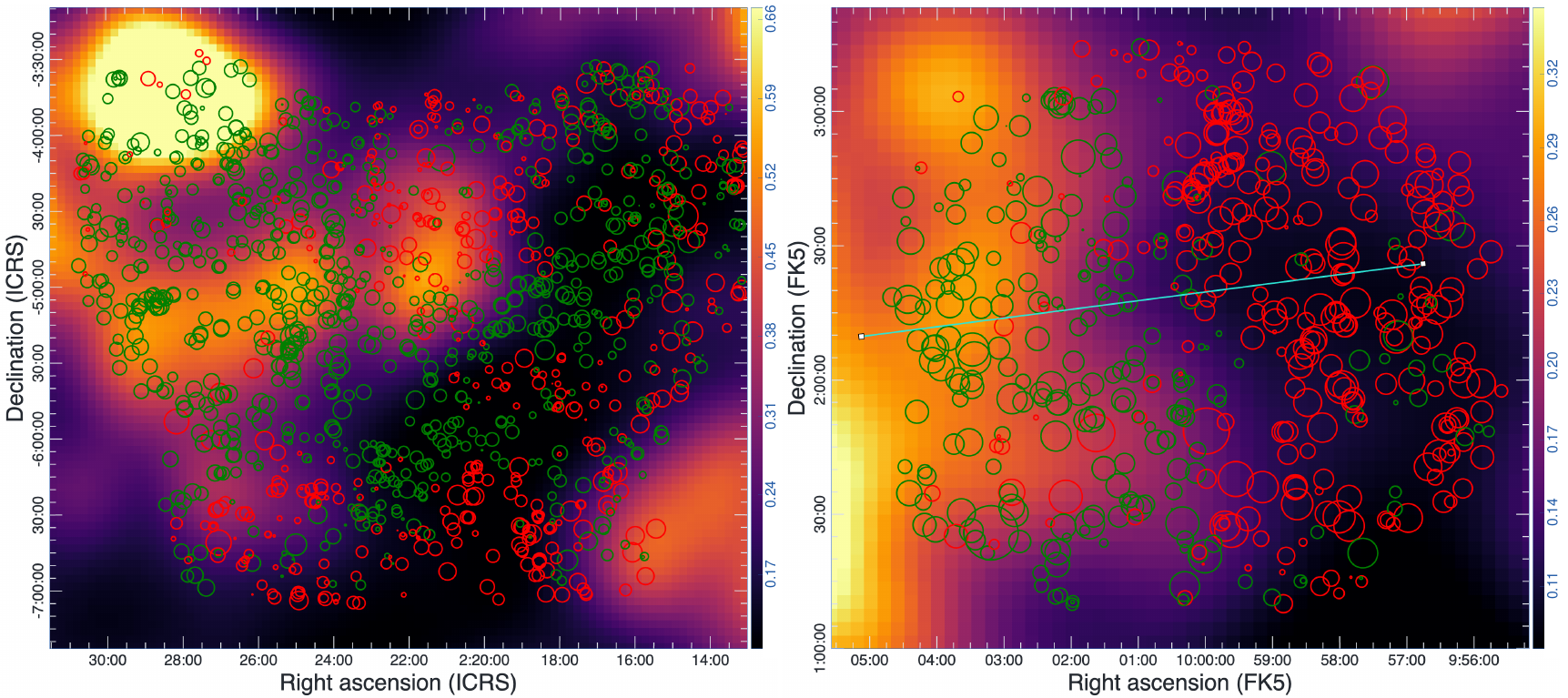}
    \caption{RMs in the XMM-LSS field (left) and COSMOS field (right) on Planck free-free Emission Measure images. The line on the COSMOS image indicates the loci for the profiles in 
    Figure~\ref{fig:COSMOS_profiles}.
    }
    \label{fig:free-free}
\end{figure*}

\subsection{Spatial Variation of Faraday depth and the Galactic ISM}
\label{sec:ISM}

At the high Galactic latitudes of these fields ($-59^{\circ}$ for XMM-LSS 
and $+42^{\circ}$ for COSMOS) the Faraday screen will be produced by the
ISM in the Solar neighbourhood.
The observed Faraday depths, $\phi_{\rm obs}$, for both fields
are plotted on the neutral hydrogen emission from 
HI 4$\pi$ survey (HI4PI; \citealt{hi4pi_2016}) in Figure~\ref{fig:HI}.
The map
gives $N_{\rm HI}$ in units of ${\rm cm}^{-2}$, integrated over
$|v_{\rm LSR}|<600~{\rm km\,s^{-1}}$.
Figure~\ref{fig:free-free} shows the Faraday depths on 
the Planck free--free Emission Measure map \citep{Planck_2015}. 
The free-free emission was derived with the
\textsc{Commander} Bayesian component-separation method, which jointly
models the Planck, WMAP, and Haslam 408-MHz intensity data to separate
free--free emission from the CMB, synchrotron, anomalous microwave
emission, CO, and thermal dust \citep{Planck_2015}. At high
Galactic latitude the conversion to emission measure is 
based on an electron temperature of $7000\,{\rm K}$.

There are striking correlations between the spatial structure
of the Faraday depths and the neutral and ionised ISM.
The COSMOS field is seen to reside in a void 
of neutral hydrogen.  The eastern side of the void, where the 
radio source Faraday depths are positive, coincides with a region
of enhanced free-free emission.  The free-free emission
traces the shape of the edge of the HI cloud. The magnetic reversal appears to bisect the HI void and follow the rise in free-free emission.
In XMM-LSS, the northern reversal also appears associated
with a region of higher free-free emission.  In contrast
the southern reversal at the bottom of the image shows
little free-free emission but is associated with a cloud of higher HI column density
 
\cite{Foster_2013} explored the Faraday rotation in the 
neutral medium using HI column densities and Faraday
RMs in the plane of the Galaxy from the Canadian Galactic
Plane Survey \citep{Taylor_2003}. They found a clear correlation between
neutral column, $N_{\rm HI}$, and RM, which indicates a substantial contribution from the neutral hydrogen column to the Galactic Faraday screen.
Assuming that the Faraday rotation and HI column occur over the same
path length, the average magnetic field along the path can be derived independent of path length 
\begin{equation}
<B_{||}> = 3.8 \times 10^{-3} \biggl ( \frac{1}{\langle x_e \rangle} - 1 \biggr )  \biggl ( \frac{N_{\rm HI}}{10^{21}} \biggr )^{-1} {\rm RM}
\end{equation}
Here $\langle x_e \rangle$ is the path averaged ionisation fraction of the neutral hydrogen, $N_{\rm HI}$ is in cm$^{-2}$ and
RM in rad\,m$^{-2}$.
The physical length of the column of HI is given by
\begin{equation}
L_{\rm HI} = \frac{N_{\rm HI}}{n_{\rm HI}f},
\end{equation}
where $n_{\rm HI}$ is the average HI volume density and $f$ is the
filling factor.

Neutral hydrogen in the ISM is present in two states, the Warm Neutral Medium (WNM) with typical density in the solar neighbourhood of $\sim$0.4 cm$^{-3}$, ionisation fraction <$x_e$> of $8\%$ \citep{Jenkins_2013} and
scale height of 265 pc \citep{Dickey_1990}, and
a Cold Neutral Medium (CNM) with typical density of 10-100 cm$^{-3}$, ionisation fraction of $10^{-3} - 10^{-4}$ and a scale height for 
$N_{\rm HI} > 10^{19.5}$\,cm$^{-2}$ of 50 pc \citep{Rybarczyk_2024}.

The column of hydrogen in the bright HI cloud in Figure~\ref{fig:HI}
is $3-4 \times 10^{20}$\,cm$^{-2}$.
From 21-cm absorption line studies \cite{Patra_2024} deduce a
threshold column of $\sim$$2\times 10^{20}$\,cm$^{-2}$ to form
the CNM, and infer a filling factor of $\sim$0.12.  
If we adopt CNM value of $n_{\rm HI}$ = 20, <$x_e$> = 10$^{-3}$ and
$f$ = 0.12, the mean magnitude of the line-of-sight field in the high
column density cloud in XMM-LSS is $|B_{||}| = 11$\,$\mu$G and
the mean column length is $L_{\rm HI} = 43$\,pc, consistent with 
the scale height of the CNM. 
If we instead used typical WNM values the inferred magnetic field
is lower by an order of magnitude and the column length would
be almost 1 kpc, much larger than the WNM scale height.

Magnetic field values of $\sim$10\,$\mu$G are consistent with 
those associated with the magnetic reversal in COSMOS and  the northern magnetic reversal in XMM-LSS.
The free-free Emission Measure is related to the integrated
electron density along the line of sight, 
\begin{equation}
EM = \int n_e^2 dL \quad {\rm cm}^{-6}\,{\rm pc}.
\end{equation}
The RM is
$RM = 0.81 \int n_e B \cdot dL$ for $n_e$ in cm$^{-3}$, $B$ in $\mu$G, and $dL$ in pc.  Taking line of sight average quantities over
a Faraday screen of depth $\Delta L$, we can write for the 
coherent line-of-sight magnetic field
\begin{equation}
<B_{||}> = 1.23\, {\rm RM}\, \bigl ( EM \cdot \Delta L \bigr )^{-\frac{1}{2}} 
\label{eqn:B_from_EM}
\end{equation}

\begin{figure}
    \centering
    \includegraphics[width=0.98\columnwidth]{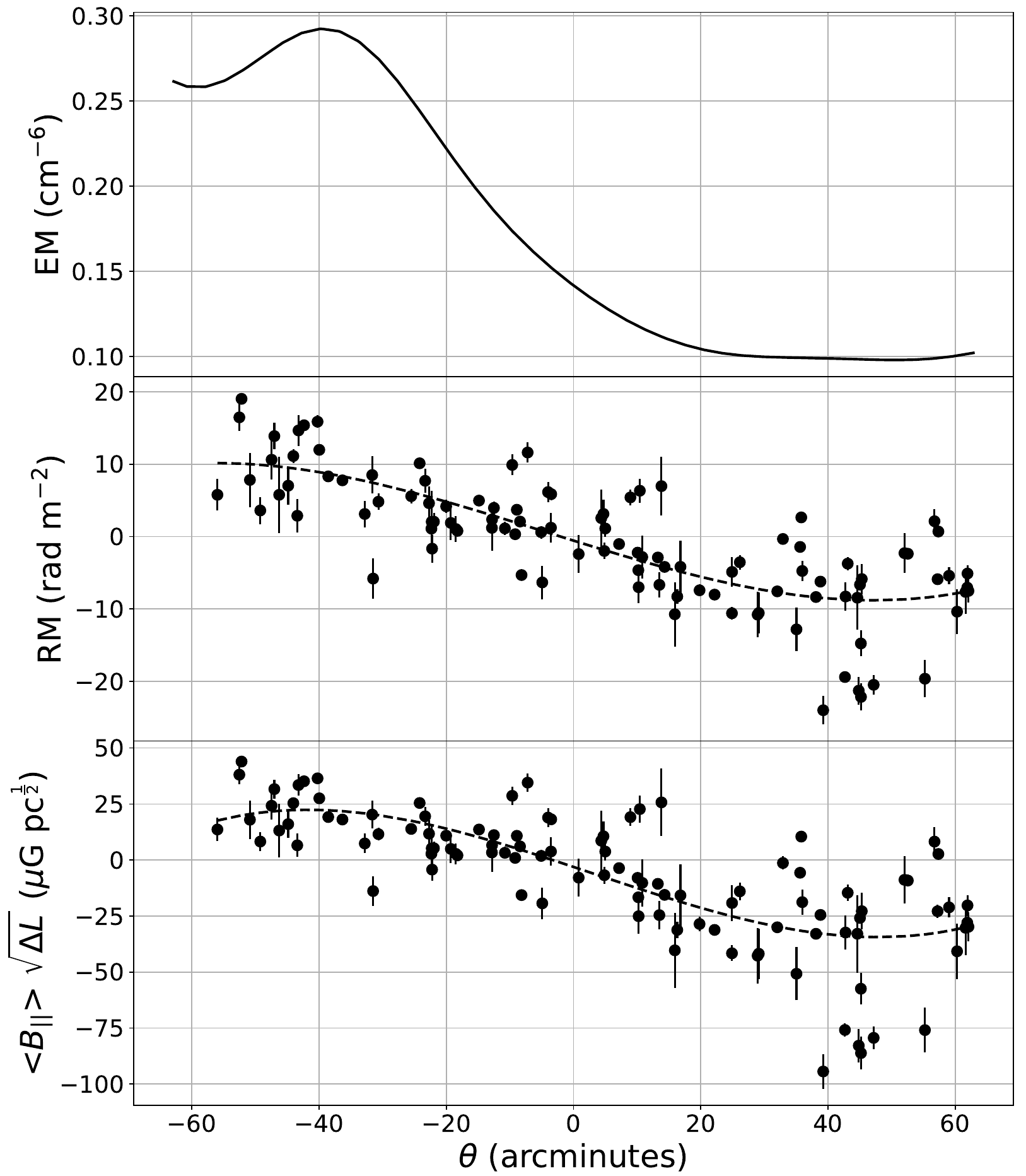}
    \caption{
    Planck Emission Measure (top), observed RM (middle) and inferred line-of-sight magnetic field (bottom) along the line segment shown in the COSMOS field in Figure~\ref{fig:free-free}.
  }
    \label{fig:COSMOS_profiles}
\end{figure}

The region of free-free emission in COSMOS complements the
shape of the neutral hydrogen cloud, and fills approximately
half of the neutral hydrogen void. If the free-free emission is
associated with the HI, we take as an upper limit
to $\Delta L$ to be the scale height of the CNM of 50\,pc. 
Figure~\ref{fig:COSMOS_profiles} shows the Planck
Emission Measure along the line that transits the magnetic
reversal in the COSMOS field in Figure~\ref{fig:free-free}.
The central panel of Figure~\ref{fig:COSMOS_profiles} is the
Faraday depths of the background sources with a perpendicular 
distance from the line less than 0.02$^{\circ}$ from the line.
The bottom panel shows the inferred $B_{||} \sqrt{\Delta L}$
from Equation~\ref{eqn:B_from_EM}.  The dashed lines are
polynomial fits to the data points.  If we take half the
amplitude  of the fit to $B_{||} \sqrt{\Delta L}$ as 
a measure of the  magnitude of $B_{||}$ then we can write
\begin{equation}
B = 2.84  \biggl ( \frac{\Delta L}{100 {\rm pc}} \biggr )^{-\frac{1}{2}} \mu G 
\end{equation}
For $\Delta L$ between 10 and 50 pc the magnetic field is between
4-9 $\mu$G.

\begin{figure}
    \centering
    \includegraphics[width=0.95\columnwidth]{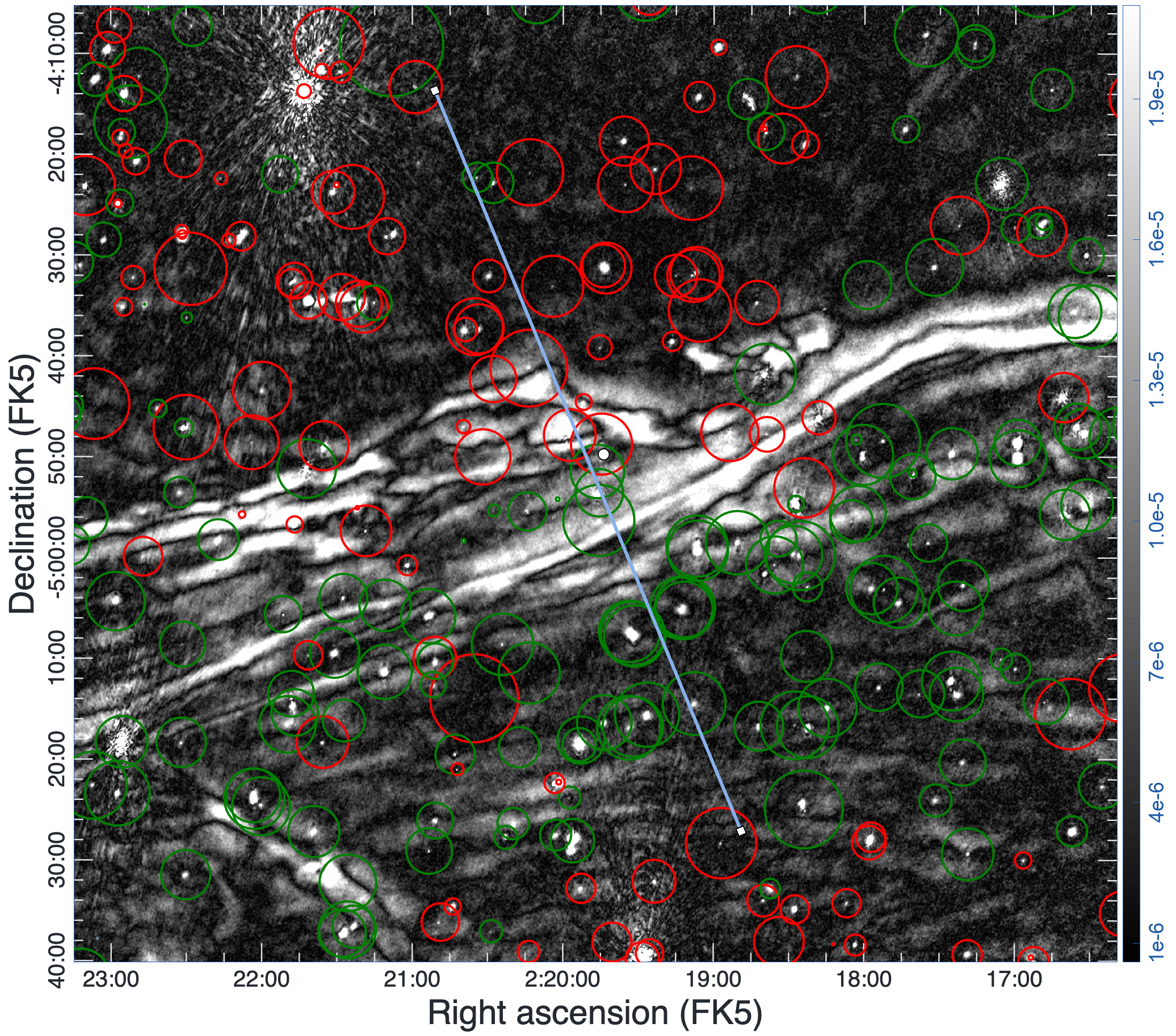}
    \caption{Close up of the filamentary structure in polarized intensity in XMM-LSS coincident with the magnetic field reversal. The circles
    are RMs of radio sources as in Figures~\ref{fig:fd_on_images}.
    The line shows the locus of the profiles shown in Figure~\ref{fig:XMMLSS_profiles}.}
    \label{fig:PI_line}
\end{figure}

\begin{figure}
    \centering
    \includegraphics[width=0.98\columnwidth]{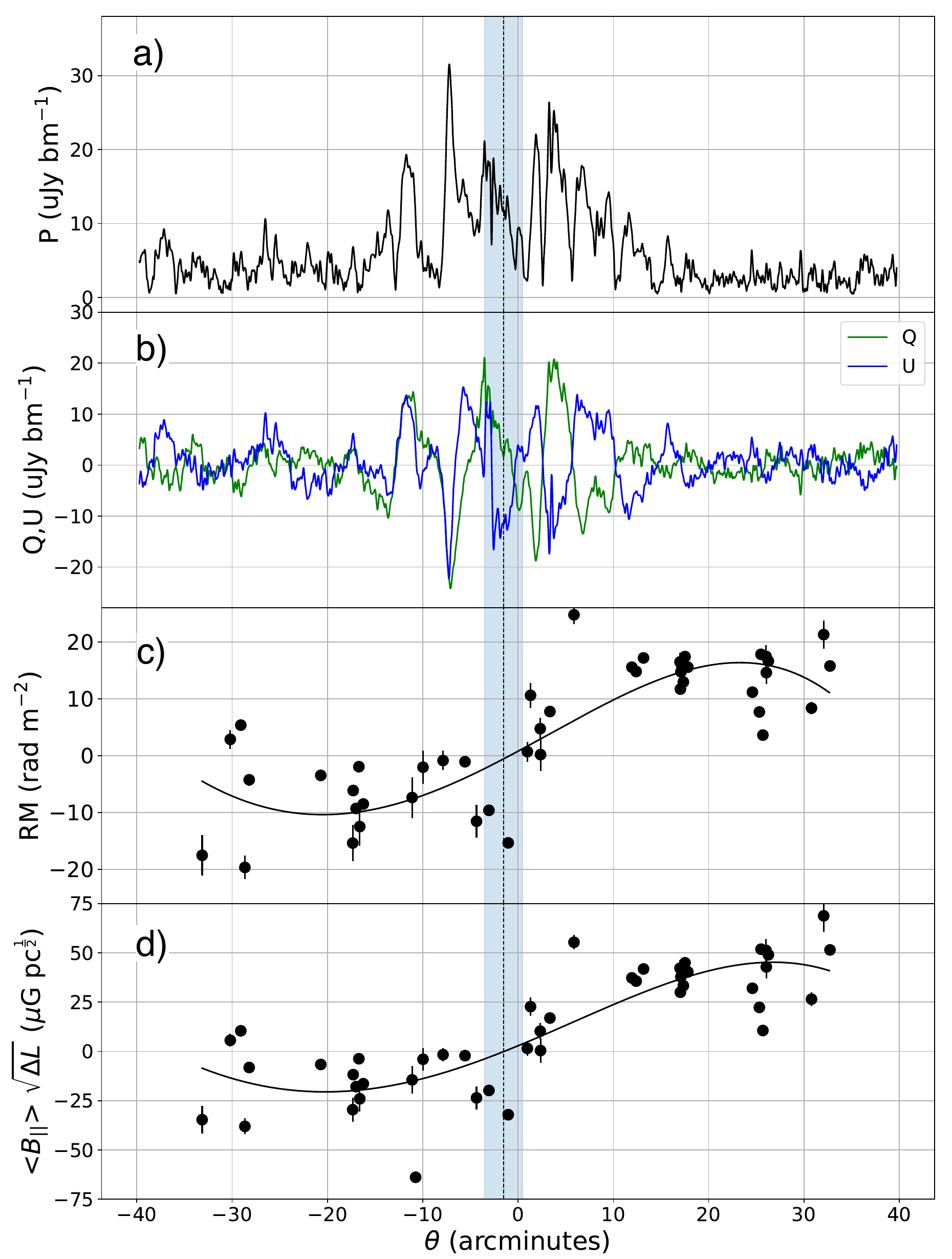}
    \caption{
    Profiles along the line segment through the filamentary
    structure shown in Figure~\ref{fig:PI_line}: (a) polarized intensity,
    (b) Stokes $Q$ and $U$, (c) RM and (d) line-of-sight
    magnetic field.  The vertical dashed line and the blue shaded
    region marks the location of the magnetic field reversal from the fit shown in (d).
  }
    \label{fig:XMMLSS_profiles}
\end{figure}

The northern magnetic reversal in XMM-LSS also appears in a region
of low $N_{HI}$ and enhanced free-free emission. As seen in 
Figure~\ref{fig:fd_on_images}, it also coincides with strong
filamentary structure in the diffuse polarized emission. 
The reversal and the filamentary structure is presented in more detail in Figure~\ref{fig:PI_line}.  It is interesting to explore the
possible relationship between the diffuse polarization filaments and
the magnetic reversal.

Profiles of the diffuse polarization emission and the background Faraday depths along the line in Figure~\ref{fig:PI_line} are
shown in Figure~\ref{fig:XMMLSS_profiles}. 
Figure~\ref{fig:XMMLSS_profiles} (a) and (b) are the linearly polarized intensity and Stokes $Q$ and $U$ intensities.
As done for the COSMOS profile, Figure~\ref{fig:XMMLSS_profiles}(c) shows the RMs from polarized
radio sources within 0.2$^{\circ}$ of the line.  
Using the Planck free-free EM and
the observed RMs, $B_{||} \sqrt{\Delta L}$  from Equation~\ref{eqn:B_from_EM}.
is shown in Figure~\ref{fig:XMMLSS_profiles}(d). 
The solid curves in are a third-order, polynomial fit to the data.
The peak to peak amplitude of the fit to $B_{||} \sqrt{\Delta L}$
yields a magnitude for $B_{||}$ of
\begin{equation}
B_{||} = 3.29  \biggl ( \frac{\Delta L}{100 {\rm pc}} \biggr )^{-\frac{1}{2}} \mu G 
\end{equation}
There is a rough anti-correlation between free-free emission and $N_{HI}$ in XMM-LSS.
For $\Delta L$ between 10 and 50 pc the magnetic field is between
4.6-10.4 $\mu$G.

The vertical dashed line in all panels of Figure~\ref{fig:XMMLSS_profiles} shows the location of the magnetic field reversal, $\theta_r$, from the
fitted curve in panel d).  
The blue shaded region indicates $\theta_r \pm 2$\,arcminutes.
The location of the reversal occurs at the centre of the region of peaks in polarized intensity, and the range of strong polarized 
intensity matches the range of high slope in RM between the
extrema in panel c). 
The presence of the polarized filaments is thus related to the
line-of-sight magnetic field reversal in the foreground screen.

The structure in $Q$ and $U$ in relation to the location of the reversal is noteworthy.  
For  $\theta > \theta_r$, $Q$ and $U$ are consistently out of phase.
They have approximately the same, but diminishing amplitude of opposite sign, and both transit zero at the same locations.  
In contrast for $\theta < \theta_r$, $Q$ and $U$ are in phase.
In traversing the reversal, the phase difference between
$Q$ and $U$ changes by $\pi$ over an angular distance of a few arcminutes.

\begin{figure}
    \centering
    \includegraphics[width=0.9\columnwidth]{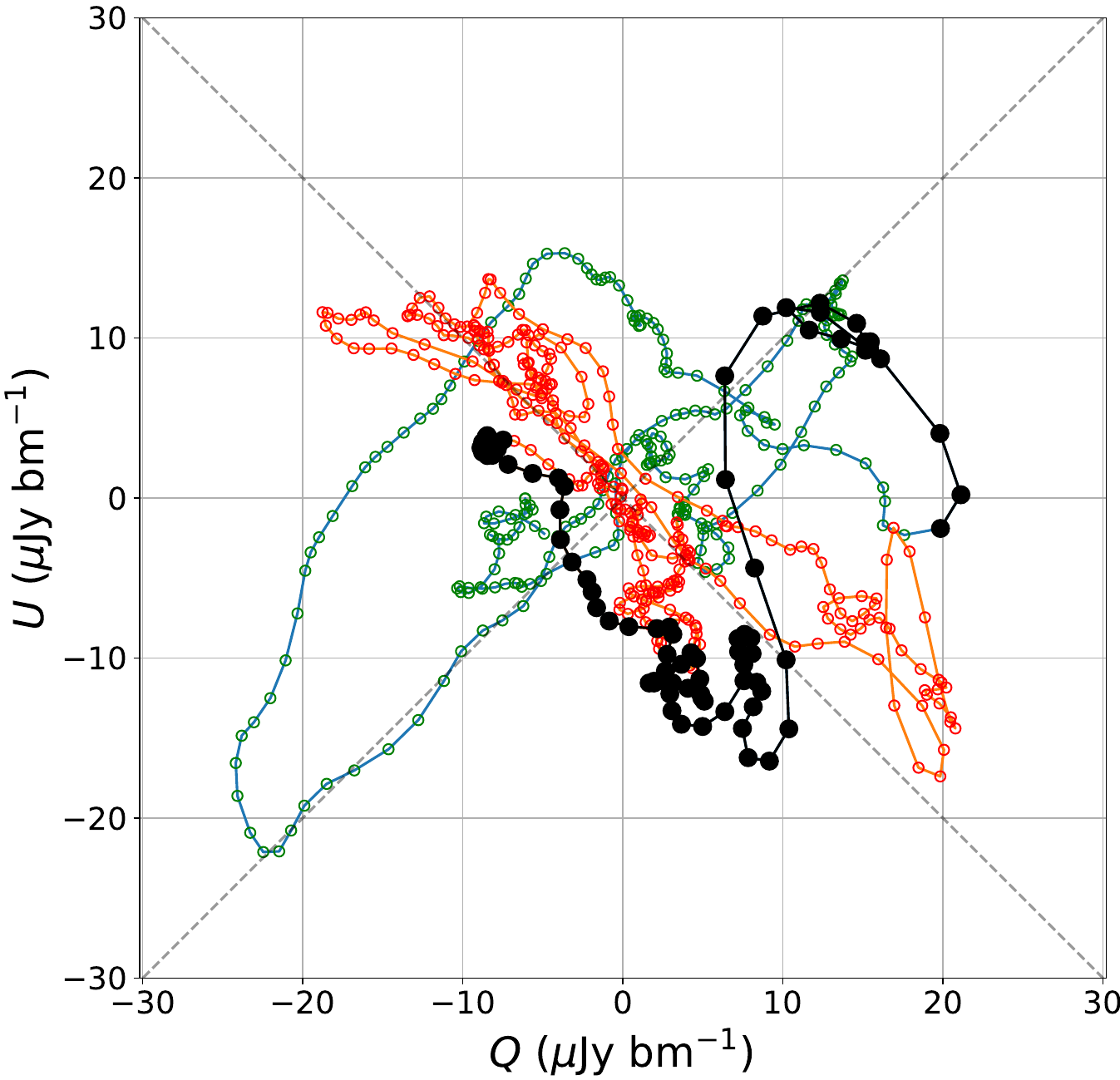}
    \caption{
    Q versus U from Figure~\ref{fig:XMMLSS_profiles} (b). Green: 
    for $\theta < \theta_r$ and $B_{||} < 0$. Red: $\theta > \theta_r$ with positive $B_{||}$. Black points are within blue interval within $\pm 2 \arcmin$ of $\theta_r$. Across the reversal
    the position angle changes by 90$^{\circ}$
    }
    \label{fig:QU}
\end{figure}

This is further illustrated in Figure~\ref{fig:QU} that shows the track in the $Q$,$U$ diagram. The polar angle in this diagram is twice the polarization angle of the emission. As the track passes through the reversal, the polarization angle jumps by $90^\circ$. 
A $90^\circ$ change in polarization by Faraday rotation at a wavelength of 20 cm requires a change in Faraday depth of $39\ \rm rad\ m^{-2}$. Such changes in Faraday depth are not consistent with the change in RMs of the background sources on an angular scale of a few arcminutes. Also, the gradient in polarized intensity is resolved. The depolarization regions between peaks is not just a result of a discontinuity in Faraday depth within the beam. The maximum polarized intensity remains close to $20\ \rm \mu Jy\ beam^{-1}$ across several depolarization and repolarization cycles, unlike the depolarization and repolarization of a uniform slab of plasma mixed with synchrotron emission. 

The pattern of depolarization and repolarization along a path where the polarization angle remains constant is puzzling. There is no detectable total intensity associated with the diffuse polarization. This means that the total intensity is very smooth and effectively resolved out at the shortest baselines. The data are consistent with a non-emitting Faraday screen that is mostly illuminated from behind, since the RM of the diffuse emission is the same as the RM of the background sources. We cannot exclude diffuse polarized emission in the foreground that must necessarily have near zero Faraday depth. Together with the polarized emission from the screen, we may expect two components in Faraday depth. In principle, two Faraday thin components of equal amplitude and Faraday depth of opposite sign could create a pattern of depolarization and repolarization, but this cannot apply here because the Faraday depth gradients must be much larger than observed.

The likelihood of smooth polarized synchrotron emission that is resolved out by the shortest baselines raises the possibility that the true mean of $Q$ and $U$ is significantly non-zero. A non-rotating resolved out component would correspond to a translation of the patterns in Figure~\ref{fig:QU} away from the origin, in a direction defined by the polarization angle of the missing diffuse component. Clearly, a resolved-out non-rotating smooth component does not substantially change the challenges posed by the pattern that we see in the spatial variation of $Q$ and $U$. A detailed model is outside the scope of this paper, but we point out that sensitive, high resolution images of the diffuse Galactic synchrotron emission reveal complex structure in the local interstellar medium also at these relatively high frequencies.

Filamentary diffuse polarized emission and sharp spatial variations in Faraday depth have also been reported in high-Galactic-latitude observations with LOFAR \citep{Jelic_2015, VanEck_2019,Erceg_2024a,Erceg_2024b}. 
These studies reveal extensive networks of polarized structures and narrow depolarization canals, some of which are aligned with H I filaments and independent tracers of the Galactic magnetic field. Such associations confirm that organized magnetized structures in the local interstellar medium can produce substantial spatial variations in polarized emission.

Our MIGHTEE observations reveal similarly intricate diffuse polarization structure, but at substantially higher frequencies and finer angular resolution. Consequently, they are sensitive to a different range of Faraday depths and depolarization conditions. A particularly useful feature of the MIGHTEE data is the simultaneous availability of a dense grid of extragalactic Faraday depths, which allows the diffuse polarized emission to be compared directly with the integrated Faraday rotation along nearby sightlines. The correspondence between these measurements, together with the observed Faraday-depth reversals, provides complementary evidence for structured magneto-ionic material at high Galactic latitude.

\section{Conclusions}
\label{sec:conclusions}

We present the first MIGHTEE polarization data release from
spectro-polarimetric imaging of the XMM-LSS and COSMOS fields
between 886 and 1510\,MHz. Rotation Measure synthesis was performed at the
positions of 117\,669 components from the MIGHTEE continuum DR1
catalogue. The median noise in the Faraday spectra is approximately
$2\,\mu{\rm Jy\,beam^{-1}}$, and residual instrumental polarization
is estimated to be below approximately 0.1--0.2\% over most
of the band. We detect polarized emission from 1805 sources:
1273 in XMM-LSS and 532 in COSMOS. The corresponding mean density
is approximately $96\,{\rm deg}^{-2}$, and the median uncertainty
in Faraday depth is $1.3\,{\rm rad\,m^{-2}}$.

Approximately 73\% of the detections are adequately
represented by a single unresolved Faraday component. The remaining
27\% show evidence for a resolved or additional component.
Faraday complexity is strongly associated with low fractional
polarization: approximately 70\% of sources near
$p=1\%$ are complex, compared with approximately 15\%
near $p=10\%$.


Strong depolarization ($\beta$ much less than zero) occurs
predominantly among steep-spectrum sources, and is frequently
associated with Faraday-complex spectra. Approximately 25\%
of the sample has $\beta>0$, corresponding to fractional
polarization increasing toward longer wavelengths; this fraction
rises to approximately 37\% for sources with
$\alpha>-0.5$. 
Such repolarization may arise from the superposition of unresolved polarized components with different spectral indices or Faraday depths, producing frequency-dependent spectral mixing and vector interference \citep{Farnsworth_2011,OSullivan_2012,Farnes_2014}.

The spectral properties of sources with and without detected
polarized emission diverge toward faint flux densities. Both groups
initially flatten with decreasing flux density, but sources not
detected in polarization re-steepen below approximately 2\,mJy,
reaching $\alpha\simeq-0.7$ near 0.2\,mJy. polarization detections
instead continue to flatten gradually, reaching
$\alpha\simeq-0.6$. Among significantly curved spectra, the
polarization-detected population changes rapidly from predominantly
negative to predominantly positive curvature below approximately
2\,mJy. Positive curvature corresponds to flattening toward higher
frequencies and is consistent with increasingly complex or
multi-component spectra. Sources not detected in polarization
show a weaker and more gradual transition, potentially because this
sample includes intrinsically polarized sources lying below the
polarization-detection threshold.

The median polarization spectral index also increases toward faint
flux densities, from $\beta\simeq-1$ above 10\,mJy to approximately
zero at a few hundred $\mu$Jy. The faint polarization detections
therefore preferentially select sources with weak
wavelength-dependent depolarization.

For sources brighter than 10\,mJy, where the polarization sample
is nearly complete to the leakage threshold, the fractional-
polarization distribution is described by a lognormal with
$p_{\rm med}=2.02\pm0.12\%$and
$\sigma_{\ln p}=1.07\pm0.04$. Applying this distribution to all
continuum sources reproduces the polarization-detection rate
only above approximately 8\,mJy and increasingly over predicts the
rate at lower flux densities. 

We therefore modelled the parent fractional-polarization distribution
independently in flux-density bins by simultaneously matching the
polarization-detection fraction and the median fractional polarization
of the detections. The inferred distribution changes below a few
mJy: $p_{\rm med}$ decreases while $\sigma_{\ln p}$ increases from
approximately 1.1 above 3\,mJy to approximately 2.9 below 1\,mJy.
The apparent increase in the fractional polarization of detected
faint sources is consequently produced primarily by selection of the
high-$p$ tail of an increasingly broad parent distribution, rather
than by an increase in the median polarization of the complete
population. The lowest-flux estimates remain covariant and should
be interpreted as evidence for a lower and broader distribution
rather than as precise measurements of its parameters.

The observed source Faraday depths are closely correlated with the
Faraday depth of the surrounding diffuse Galactic emission,
demonstrating that the observed degree-scale structure is dominated
by the Galactic foreground. The nearest-neighbour distribution also
contains a significant excess below
$\theta_b=0.022^\circ$. Integration of this excess associates
approximately 341 catalogue sources, or 19\% of the
polarized sample, with physical multi-component systems. These
components have higher fractional polarization and smaller
differences in Faraday depth than randomly associated neighbours.

We estimate the Galactic foreground at each source using the
median Faraday depth of its ten nearest neighbours beyond
$\theta_b$. The resulting foreground-subtracted Faraday depths have
a median consistent with zero and an error-corrected RMS of
$13.5\pm0.2\,{\rm rad\,m^{-2}}$ when all fractional polarizations are included. The distribution is strongly
non-Gaussian, and its dispersion increases from approximately
$2.7\,{\rm rad\,m^{-2}}$ above 10\% polarization to
approximately $19\,{\rm rad\,m^{-2}}$ near 0.5\%. Over the
same interval, the median $\beta$ changes from approximately zero
to $-2$. The association between low fractional polarization,
strong depolarization, Faraday complexity and increased residual
Faraday-depth dispersion indicates that much of the additional
variance arises in magneto-ionic material intrinsic or local to the
radio sources.

The value $\beta\simeq-2$ in the lowest-polarization bin is
consistent with the strong-depolarization asymptote of a correlated
external Faraday screen of the type described by
\citet{Tribble_1991}. It is substantially less negative than the
predictions of the simple external and internal Burn laws. This
comparison favours correlated or partially resolved Faraday
structure in an external screen as an ensemble description of the
strongly depolarized sources, although detailed modelling is
deferred to future work.

Finally, the dense source grid and the diffuse polarized emission
reveal coherent structure and abrupt reversals in the Galactic
line-of-sight magnetic field on sub-degree scales. These reversals
are associated with structures in the neutral and ionized
interstellar medium. The inferred coherent line-of-sight magnetic
fields are several to approximately $10\,\mu{\rm G}$. In XMM-LSS,
the strongest polarized filaments are spatially associated with the
gradient through one of these reversals.

The MIGHTEE polarization data demonstrate that future dense
Faraday grids must account simultaneously for Galactic structure
on arcminute and sub-degree scales, source-local Faraday rotation,
multi-component radio galaxies and flux-dependent polarization
selection. The released images, cubes, spectra and catalogues
provide the data required to investigate these effects and to
develop the foreground and population models needed for magnetic-
field studies with the SKA and its precursors.

\section{Data Availability}  

The raw MeerKAT visibilities for which any proprietary period has expired can be obtained from the SARAO archive at \url{https://archive.sarao.ac.za}. 
Spectro-polarimetric data and images as well as Rotation Measure synthesis results from this paper are provided as FITS image and data
files  at the MeerKAT science archive at
\url{https://doi.org/10.48479/qrtt-y421}, and on the public data repository of the IDIA science gateway at
\url{gateway.idia.ac.za}.
There are four data sets for each field.

\begin{enumerate}
    \item[1.] Spectro-polarimetric $I,Q,U,V$ image cubes and broad-band multi-term, multi-frequency synthesis images as described in section \ref{sec:images} and Table~\ref{tab:images}.
    
    \item[2.] Catalogue files of polarized intensity Rotation Measure synthesis results for all
    MIGHTEE DR1 continuum sources with broad-band, MT-MFS mosaic image weight greater than 0.3.  The majority of these sources are undetected in 
    polarization. However the position and amplitude of the maximum in the Faraday depth spectra is reported for each source as well as the noise in the Faraday depth spectra.  In addition the parameters of the fits to the in-band Stokes $I$ spectrum (spectral index and curvature, Eqn~\ref{eqn:specfit}) are provided for each source. 
    Source IDs in this and all catalogue data sets are those in the 
    MIGHTEE DR1 8.9 arc second resolution catalogues.
    
    \item[3.] Fits file for all source in item 2, with the extracted spectro-polarimetry in the form of the on-source $I,Q,U,V$ spectra and the model Stokes $I$ spectrum and at the pixel of peak $I$, and the annular ``background'' mean and rms spectra. 
    
    \item[4.] Catalogues of the value-added polarization products for all
    detected polarized sources. 
\end{enumerate}
Details of the quantities in columns in each fits catalogue are provided with the MeerKAT science data archive and public data repositories.


\section*{Acknowledgements}
The MeerKAT telescope is operated by the South African Radio Astronomy Observatory, which is a facility of the National Research Foundation, an agency of the Department of Science and Innovation.
This work was carried out using the data processing pipelines developed at the Inter-University Institute for Data Intensive Astronomy (IDIA) and available at \url{https://idia-pipelines.github.io}. IDIA is a partnership of the University of Cape Town, the University of Pretoria, the University of the Western Cape.
We acknowledge the use of the ilifu cloud computing facility – \url{www.ilifu.ac.za}, a partnership between the University of Cape Town, the University of the Western Cape, the University of Stellenbosch, Sol Plaatje University, the Cape Peninsula University of Technology and the South African Radio Astronomy Observatory. The Ilifu facility is supported by contributions from the Inter-University Institute for Data Intensive Astronomy, the Computational Biology division at UCT and the Data Intensive Research Initiative of South Africa (DIRISA).

This paper makes uses of CARTA, the Cube Analysis and Rendering Tool for Astronomy \citep{Wang_2026}.


\bibliographystyle{mnras}
\bibliography{main} 

\label{lastpage}
\end{document}